\documentclass{article}
\usepackage{arxiv}
\newcommand{\papertitle}{Flank-Resolved Contact Loading and Contact-Induced Secondary Loads in a Double-Offset Constant-Velocity Joint}
\newcommand{\papershorttitle}{Flank-Resolved Contact Loading}  % centre of the page header
\newcommand{\journalname}{Multibody System Dynamics}       % target journal
\newcommand{\paperauthors}{L.~Stellmach}  % PDF metadata only
\newcommand{\paperkeywords}{double-offset joint, constant-velocity joint, multibody simulation, flank-resolved contact loading, contact-induced secondary loads}
\usepackage{iftex}
\ifPDFTeX
  \usepackage[T1]{fontenc}
\fi
\usepackage{amsmath}    % must be loaded BEFORE newtxmath
\usepackage{newtxtext}  % with LuaLaTeX, this loads fontspec
\usepackage{newtxmath}  % includes the AMS symbols: do NOT load amssymb/amsfonts
\ifPDFTeX
  \usepackage{inconsolata}  % after newtxtext, which sets its own \ttdefault
\else
  \DeclareMathAlphabet{\mathsf}{\encodingdefault}{\sfdefault}{m}{n}
\fi
\usepackage{microtype}
\usepackage{mathtools}
\usepackage{bm}         % bold math symbols: \bm{\sigma}
\usepackage{cancel}
\usepackage{xfrac}      % compact fractions: \sfrac{1}{2}
\usepackage{scalerel}
\usepackage{mleftright} % \left( ... \right) without extra space
\mleftright             % ... applied to all \left/\right pairs
\usepackage{booktabs}
\usepackage{longtable}
\usepackage{colortbl}
\usepackage{arydshln}   % dashed lines; load after longtable and colortbl
\usepackage{diagbox}
\usepackage{multirow}
\usepackage{siunitx}    % units \qty{210}{\giga\pascal}, number columns S
\usepackage{graphicx}
\graphicspath{{./figs/}}
\usepackage{overpic}    % LaTeX labels on top of graphics
\usepackage{caption}
\usepackage{subcaption} % subfigures: subfigure environment or \subfloat
\usepackage{pgfplots}   % plots from data files
\pgfplotsset{compat=1.18}
\usepackage{placeins}   % \FloatBarrier
\usepackage[bottom,symbol]{footmisc}  % footnotes below floats
\usepackage[noadjust]{cite}           % sorted and compressed [1-3]
\usepackage{lineno}                   % \linenumbers (see below)
\usepackage{hyperref}
\hypersetup{
  pdftitle    = {\papertitle},
  pdfauthor   = {\paperauthors},
  pdfsubject  = {Computational Mechanics},
  pdfkeywords = {\paperkeywords},
  hidelinks,
}
\usepackage[capitalise]{cleveref}  % \cref: Fig. 1, Eq. (1), Table 1, Section 1;
\title{\papertitle}
\author{
  \href{https://orcid.org/0009-0003-0893-0173}{\includegraphics[scale=0.06]{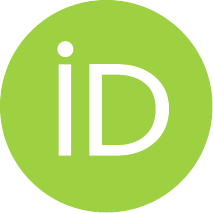}\hspace{1mm}L.~Stellmach\textsuperscript{1,$*$}}, \,
  \href{https://orcid.org/0000-0002-1269-595X}{\includegraphics[scale=0.06]{./logo/orcid.pdf}\hspace{1mm}C.~Daniel\textsuperscript{2}}, and \, 
  \href{https://orcid.org/0000-0002-8396-8265}{\includegraphics[scale=0.06]{./logo/orcid.pdf}\hspace{1mm}E.~Woschke\textsuperscript{3}}\\
  \href{mailto:laurenz.stellmach@ovgu.de}{\texttt{laurenz.stellmach@ovgu.de}}\\
  Faculty of Mechanical Engineering\\
  Institute of Materials, Technologies and Mechanics\\
  Chair of Multibody Dynamics\\
  Otto von Guericke University Magdeburg\\
  Magdeburg, 39106, Germany
}
\renewcommand{\headeright}{Preprint at \textnormal{\itshape\journalname}}
\renewcommand{\undertitle}{Preprint submitted to \textnormal{\itshape\journalname}}
\renewcommand{\shorttitle}{\papershorttitle}
\begin{document}
%
%\linenumbers   % line numbers, e.g. for the review version
%
\maketitle
\begin{abstract}
A contact-resolved multibody model is used to investigate flank-specific loads, cage guidance and contact-induced secondary loads in a rotating double-offset plunging constant-velocity joint. Two potential ball--raceway contacts per raceway are resolved and assigned to fixed geometric flanks independently of output-channel order. Six operating cases combine constant and periodic articulation at prescribed amplitudes of $0.09$, $0.18$ and $0.27\,\mathrm{rad}$, with axial plunging elastically restrained. The dominant raceway flanks carry approximately $81$--$94\,\%$ of the time-integrated compressive normal load, although simultaneous loading of opposing flanks occurs frequently. At $0.09\,\mathrm{rad}$ constant articulation, the cage exhibits a mean signed deviation of $-0.480^\circ$ from the ideal angular bisector. Cage contacts also contribute significantly to the force balance of a selected ball. Articulation generates axial and transverse contact-induced loads on the inner race; a negative moment component about the articulation axis opposes positive inclination. At larger amplitudes, the preferred geometric load paths persist, while the contact-state occurrence and secondary loads change. The results characterise the investigated elastically restrained configuration; absolute peak forces are sensitive to temporal resolution, and independent experimental validation of this joint configuration is not available.
\end{abstract}
\footnote[0]{$^*$Corresponding author. The superscript numbers indicate the order of the authors.}
\renewcommand*{\thefootnote}{\arabic{footnote}}
\setcounter{footnote}{0}

\section{Introduction}\label{sec:introduction}

Constant-velocity joints (CVJs) transmit torque between shafts at different orientations while maintaining equal instantaneous input and output angular velocities in the ideal case~\cite{Watson2013}. Ball-type designs can additionally accommodate axial displacement. Their internal contacts transmit both the driving torque and secondary forces and moments to adjoining drivetrain components~\cite{SeherrThoss2006,Lim2009}. Time-varying contact loading can contribute to drivetrain vibration and is therefore relevant to the assessment of electrified drivetrains.

The force distribution depends on raceway geometry, cage guidance, clearance and friction. Hayama~\cite{Hayama2001} analysed forces in a double-offset joint (DOJ). Ichikawa and Watanabe~\cite{IchikawaWatanabe1996} examined its kinematics and clearance effects, while Kimata et al.~\cite{Kimata2004Dynamics,Kimata2004Experiments} combined dynamic analysis and experimental investigations of ball-type CVJs. Serveto et al.~\cite{Serveto2008} investigated geometry and friction effects on secondary torque. Related kinematic and tolerance studies are reported in~\cite{PennestriValentini2008,Valentini2014,Pennestri2015}. Dynamic contact behaviour has also been examined for cross-groove joints~\cite{Simpson2023,Simpson2023Dynamics}.

Contact-resolved models require efficient geometric detection at repeatedly changing interfaces. Alongside general multibody contact approaches~\cite{Hippmann2004,Wriggers2006} and polygon-based representations~\cite{Shen2010}, Marter et al.~\cite{Marter2020} modelled the ball--raceway and cage interfaces of a plunging CVJ. Circle--ellipse intersection procedures for ball--raceway contact were subsequently presented in~\cite{DanielEtAl2026,Stellmach2026}. These geometric procedures form the basis of the present simulation and are not introduced as new contact-detection algorithms.

The central question of this study is how articulation redistributes the
internal contact loading between the torque-carrying raceway flanks, the
opposing flanks and the cage, and which contact-induced loads accompany this
redistribution on the inner race. In particular, we examine whether a raceway
flank can dominate the integrated normal load even when the opposing flank
is engaged repeatedly. Such simultaneous load paths are not captured by a
description restricted to a single torque-carrying flank.

A contact-resolved multibody model is applied to a rotating double-offset
plunging CVJ with elastically restrained axial motion. Constant and periodic
articulation at three amplitudes are compared. The contribution lies in
quantifying the occurrence \emph{and} integrated force contribution of
opposing raceway flanks for a selected ball, assessing the cage-window loads in the ball-force
balance, and relating the changing contact states to contact-induced axial
forces and moments on the inner race. The geometric search algorithm
follows earlier work~\cite{DanielEtAl2026,Stellmach2026}; the present
study focuses on the resulting load-transmission mechanisms. A separate
temporal-resolution study assesses the stability of integrated load measures
and the sensitivity of sampled force peaks.

\section{Multibody Formulation}\label{sec:mbs}

\subsection{Multibody model and boundary conditions}\label{subsec:mbs_model}

\begin{figure}[h]
    \centering
    \includegraphics[width=0.75\linewidth]{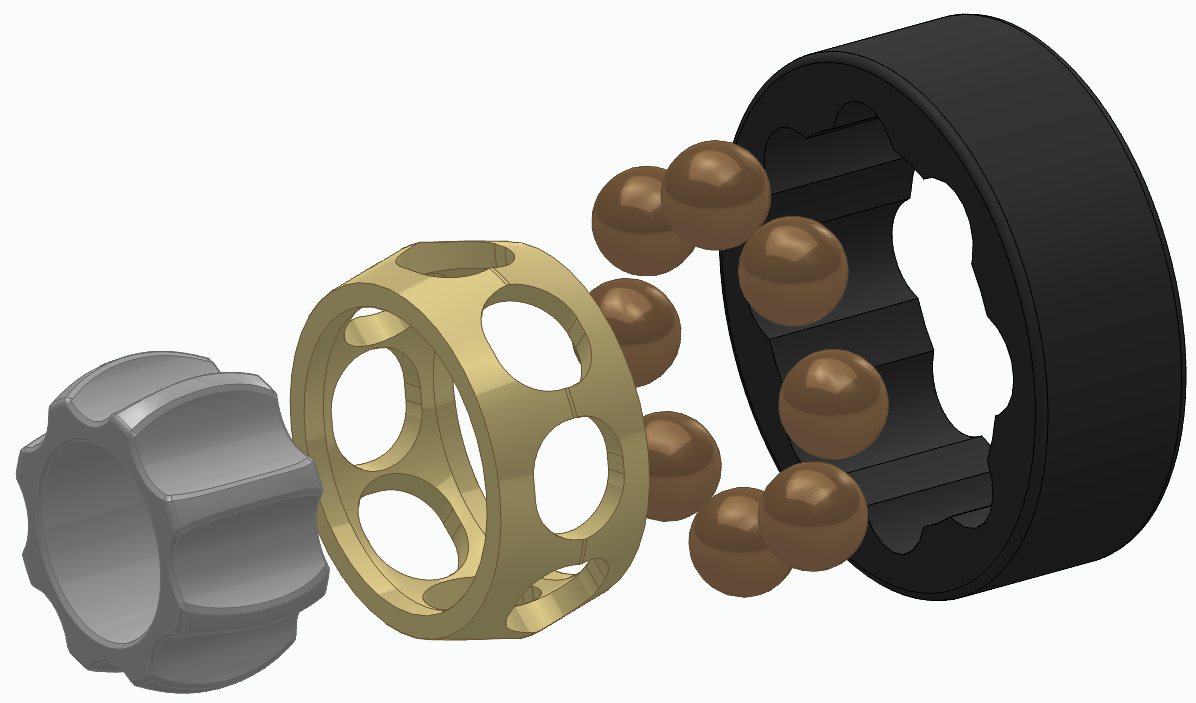}
    \caption{Exploded illustration of a double-offset constant-velocity joint, showing the inner race, ball cage, balls, and outer race. The CAD geometry is illustrative and does not represent the dimensions of the investigated joint.}
    \label{fig:joint_exploded}
\end{figure}

The joint is represented within the in-house multibody dynamics solver EMD.
The inner race, outer race, cage and individual balls
are modelled as rigid bodies, whereas local deformation
at their interfaces is taken into account through
compliant contact forces.
The multibody approach allows the motion and interaction
of the joint components to be investigated without
requiring a finite-element discretisation of the
individual bodies.
This reduces the computational effort associated with
the repeated evaluation of changing contact conditions
during continuous rotation and articulation.
The principal joint components are illustrated in
Fig.~\ref{fig:joint_exploded}.

The general equations of motion are expressed as
\begin{align}\label{eq:motion}
    \mathbf{M}(\mathbf{z})\ddot{\mathbf{z}}
    + \mathbf{h}_{\omega}(\mathbf{z},\dot{\mathbf{z}})
    = \mathbf{F}_{\mathrm{ext}},
\end{align}
where $\mathbf{z}$ denotes the generalised coordinates,
$\mathbf{M}$ the mass matrix and $\mathbf{h}_{\omega}$
the velocity-dependent inertia terms.
The vector $\mathbf{F}_{\mathrm{ext}}$ contains the
applied loads and contact forces expressed as generalised forces.
Equation~\eqref{eq:motion} provides a schematic dynamic balance: the fixed outer-race degrees of freedom and the reference-body motion are imposed kinematically, while the compliant articulation coupling enters through the applied generalised forces. The equations are integrated in time using the numerical settings given in Section~\ref{subsec:operating_condition}.

For the investigated operating conditions, the outer race is constrained in its three translational degrees of freedom and in rotation about the $x$- and $y$-axes, while rotation about the $z$-axis remains free. The inner race rotates about its shaft axis and is articulated about the $x$-axis of the inertial coordinate system (ISYS). Its prescribed articulation is transmitted through a finite-stiffness, damped five-degree-of-freedom coupling to a reference body with prescribed time-dependent motion (rheonomic excitation); relative rotation about the coupling's local $z$-axis remains free. This coupling also restrains, but does not kinematically eliminate, axial plunging. The articulation angles about the $x$- and $y$-axes are denoted by $\alpha$ and $\beta$, respectively. The cage orientation, ball positions, and resulting contact forces and moments are determined within the coupled multibody simulation.

The resultant contact force $\mathbf F_{\mathrm{c,IR}}$ and moment
$\mathbf M_{\mathrm{c,IR}}$ are evaluated on the inner race about its
reference marker in the inertial coordinate system (ISYS). The joint-contact
routine is the first force element in the EMD input; the elastically damped
articulation coupling is force element four. Both supply the forces and
moments acting on their respective inner-race attachment markers. The
coupling reaction $\mathbf F_{\mathrm{b,IR}}$ is evaluated separately
from the joint-contact load, while its moment is transported to the
contact reference marker for consistent comparison (Section~\ref{subsec:analytical_load_checks}).

\subsection{Contact-force evaluation}\label{subsec:contact_forces}

The interaction of the joint components is represented
by normal and tangential contact forces and an
additional spin-friction moment.
The latter accounts for frictional resistance to
relative rotation about the contact normal, which
is not represented by the tangential point-contact
force.

The required contact points are obtained from the
geometric procedures described in
Section~\ref{sec:contact_detection}.
The normal contact force is calculated using a
Hertz-based point-contact law, which represents
nonlinear contact compliance based on the local
surface geometry and material properties
\cite{Hertz1882,Johnson1982}.
Normal damping and regularised friction are included
to account for dissipative contact interactions
\cite{Popov2010}.

Consider a potential contact between bodies 1 and 2, with contact points $\mathbf{c}_1$ and $\mathbf{c}_2$ expressed in the inertial frame. Their instantaneous velocities are
\begin{equation}\label{eq:contact_velocities}
    \mathbf{v}_{\mathrm{c},i}
    =\mathbf{v}_i+\boldsymbol{\omega}_i\times(\mathbf{c}_i-\mathbf{r}_i),
    \qquad i\in\{1,2\}.
\end{equation}
The relative contact velocity and its normal and tangential components are defined by
\begin{align}
    \mathbf{v}_{\mathrm{rel}}&=\mathbf{v}_{\mathrm{c},2}-\mathbf{v}_{\mathrm{c},1},\\
    v_{\mathrm{n}}&=\mathbf{v}_{\mathrm{rel}}\cdot\mathbf{n},\\
    \mathbf{v}_{\mathrm{t}}&=\mathbf{v}_{\mathrm{rel}}-v_{\mathrm{n}}\mathbf{n},
\end{align}
where $\mathbf{n}$ is the contact-normal direction adopted by the contact model. The relative angular velocity projected onto the normal direction,
\begin{equation}
    \Delta\omega_{\mathrm{spin}}=(\boldsymbol{\omega}_2-\boldsymbol{\omega}_1)\cdot\mathbf{n},
\end{equation}
is used to determine the spin-friction moment.

\subsubsection{Normal contact force}\label{subsubsec:normal_force}

The normal force is calculated using a Hertz-based point-contact formulation with linear viscous damping. The damping term provides a phenomenological representation of velocity-dependent energy dissipation during contact. For two contacting bodies with Young's moduli $E_i$ and Poisson's ratios $\nu_i$, the effective elastic parameter follows from the classical Hertzian contact formulation as~\cite{Johnson1982}
\begin{equation}\label{eq:effective_modulus}
 E_{\mathrm s}
 =\frac{2}{(1-\nu_1^2)/E_1+(1-\nu_2^2)/E_2}
 = 2E^*,
\end{equation}
where $E^*$ is the conventional reduced Hertz modulus. The sum of the signed local principal curvatures is defined as
\begin{align}\label{eq:curvature_sum}
    \kappa_{\Sigma}
    = \frac{1}{R_{x,1}} + \frac{1}{R_{y,1}}
    + \frac{1}{R_{x,2}} + \frac{1}{R_{y,2}}.
\end{align}
The radii and their signs follow the local contact-geometry convention. For the evaluation of contact stiffness, the principal curvature radii are prescribed as representative fixed values for the respective contact geometries. They are not recomputed from the instantaneous local surface curvatures as the joint moves. The geometric contact search still supplies the time-dependent contact points, normal direction and penetration depth.
For contact geometries satisfying $\kappa_{\Sigma}>0$,
the elastic force coefficient is
\begin{equation}\label{eq:hertz_coefficient}
 k_{\mathrm H}
 =\sqrt{\frac{3E_{\mathrm s}^{2}}{\kappa_{\Sigma}}
 \left(\frac{2}{3\mu_{\mathrm H}}\right)^{3}},
 \qquad \mu_{\mathrm H}=0.171.
\end{equation}

The coefficient $\mu_{\mathrm H}=0.171$ is taken from the sphere--cylinder approximation in~\cite{Daniel2013} and applied uniformly to the contact pairings with prescribed representative curvature radii. The resulting contact stiffness is therefore an approximation and does not resolve contact-specific Hertzian ellipticity.
The local penetration depth is denoted by $\delta>0$. The elastic and total signed normal forces follow as
\begin{equation}\label{eq:implemented_hertz_force}
 f_{\mathrm{N,el}}=-k_{\mathrm H}\,\delta^{3/2},\qquad
 f_{\mathrm N}=f_{\mathrm{N,el}}+d_{\mathrm N}v_{\mathrm n},
 \qquad \delta>0.
\end{equation}
The parameter $d_{\mathrm N}$ is the normal damping coefficient and $v_{\mathrm n}$ is the signed normal relative velocity. Contact activation is determined geometrically, and Eq.~\eqref{eq:implemented_hertz_force} is used without an additional restriction of the total force to compression. During contact release, the damping contribution may therefore temporarily make $f_{\mathrm N}$ positive, corresponding to a tensile force under the adopted sign convention. Such forces are an artefact of the viscous extension, not of elastic Hertz contact. In the stored histories of the selected ball, the maximum positive signed normal component among its six contact channels is $0.456\,\mathrm{kN}$ under constant and $0.314\,\mathrm{kN}$ under periodic articulation. Magnitude-based ball--cage plots can include these contributions. The flank analysis instead uses only compressive normal-force components, whereas the translational force balance retains all original signed force vectors. The damping term is a phenomenological extension of the Hertzian approximation~\cite{Hertz1882,Johnson1982,FloresLankarani2016}.

\subsubsection{Regularised tangential friction}\label{subsubsec:tangential_friction}

The tangential contact force is calculated using a
regularised Coulomb friction law.
The regularisation provides a continuous transition
through zero sliding velocity and avoids the
discontinuity of the ideal Coulomb friction law
during numerical time integration.

The parameters $\mu_0$ and $\mu_{\mathrm r}$
denote the nominal static and sliding friction
coefficients, respectively.
The effective friction coefficient depends on the
signed relative sliding velocity $v$ according to
\begin{align}\label{eq:friction_regularization}
 \mu_{\mathrm{eff}}(v)
 &=\left[\mu_{\mathrm r}
 +(\mu_0-\mu_{\mathrm r})
 \exp \left(\frac{|v|}{v_{\mathrm{g},2}}\ln(0.02)\right)\right]
 \tanh \left(\frac{\operatorname{atanh}(0.98)}{v_{\mathrm{g},1}}v\right).
\end{align}
The parameter $v_{g,1}$ controls the regularisation
near zero sliding velocity, while $v_{g,2}$ governs
the transition from the nominal static to the
sliding friction coefficient.
Since $\mu_{\mathrm{eff}}(0)=0$, the law represents a regularised friction model rather than an ideal sticking constraint~\cite{Popov2010,FloresLankarani2016}.

For $v_{\mathrm t}=\|\mathbf v_{\mathrm t}\|>0$, the tangential forces are
\begin{equation}\label{eq:implemented_friction_force}
 \mathbf F_{\mathrm T,1}=|f_{\mathrm{N,el}}|\,
 \mu_{\mathrm{eff}}(v_{\mathrm t})\frac{\mathbf v_{\mathrm t}}{v_{\mathrm t}},
 \qquad \mathbf F_{\mathrm T,2}=-\mathbf F_{\mathrm T,1}.
\end{equation}
Both vanish for $v_{\mathrm t}=0$. With the relative velocity defined above, the
frictional power of the contact pair is
\begin{equation}\label{eq:tangential_dissipation}
 P_{\mathrm T}=\mathbf F_{\mathrm T,1}\cdot\mathbf v_{\mathrm c,1}
 +\mathbf F_{\mathrm T,2}\cdot\mathbf v_{\mathrm c,2}
 =-|f_{\mathrm{N,el}}|\,\mu_{\mathrm{eff}}(v_{\mathrm t})\,v_{\mathrm t}\leq 0.
\end{equation}
The friction forces are directed against relative
tangential motion, ensuring non-positive frictional
power.
The friction force is calculated from the elastic
normal-force component $|f_{\mathrm{N,el}}|$ rather
than the total force $|f_{\mathrm N}|$.
This choice prevents transient peaks arising from
the phenomenological normal damping term from being
transferred directly to the tangential friction force.
However, it also means that the damping contribution
is not reflected in the frictional loading during
transient contact events. Consequently, the ratio of
the tangential force to the total damped normal-force
magnitude need not equal the prescribed regularised
friction coefficient. The interpretation of short
friction-force peaks must take this modelling choice
into account.

\subsubsection{Approximate spin-friction moment}\label{subsubsec:spin_friction}
Relative spin about the contact normal generates an additional
friction moment. To approximate this moment, the characteristic
contact radius is defined as
\begin{equation}\label{eq:characteristic_contact_radius}
 a_{\mathrm c}=\sqrt{\left|\frac{\delta}{\kappa_{\Sigma}}\right|},
 \qquad v_{\mathrm{spin}}=\omega_{\mathrm{spin}}a_{\mathrm c},
\end{equation}
where $\omega_{\mathrm{spin}}=\Delta\omega_{\mathrm{spin}}$ is signed.
The spin-friction moment acting on body 1 follows as
\begin{equation}\label{eq:spin_friction_moment}
 \mathbf M_{\mathrm{spin},1}
 =\mathbf n_1\,|f_{\mathrm{N,el}}|\,a_{\mathrm c}
 \mu_{\mathrm{eff}}(\omega_{\mathrm{spin}}a_{\mathrm c}).
\end{equation}
Here, $\mathbf n_1$ denotes the contact normal on body 1, with the orientation consistent with the signed spin convention. The spin direction is contained in the signed argument of $\mu_{\mathrm{eff}}$. With an equal and opposite moment acting on the contact partner, the dissipated power is
$P_{\mathrm{spin}}=-|f_{\mathrm{N,el}}|\,a_{\mathrm c}
\mu_{\mathrm{eff}}(v_{\mathrm{spin}})\omega_{\mathrm{spin}}\leq0$
for the selected relative-spin convention. 

The characteristic radius is an approximation of the local contact size. The resulting spin moment represents an additional dissipative contribution but does not resolve the shear-stress distribution over the contact patch. This simplified treatment is suitable for representing spin resistance within the multibody model, while its effect on individual moment peaks remains dependent on the chosen friction and contact parameters. The resulting moments are calculated from the contact forces and their respective lever arms, together with the additional spin-friction moments.

The nominal contact-law parameters used in the simulations are collected in Table~\ref{tab:contact_parameters}. The assigned normal damping differs between ball-related interfaces and direct cage--race contacts.

% Verify the damping parameter transfer in the Fortran model before final submission.
\begin{table}[htbp]
 \centering
 \caption{Prescribed material, friction and normal-damping parameters of the contact model. The Hertz stiffness additionally depends on the representative fixed curvature radii in Eq.~\eqref{eq:curvature_sum}.}
 \label{tab:contact_parameters}
 \small
 \begin{tabular}{p{0.56\linewidth}p{0.30\linewidth}}
 \hline
 \textbf{Parameter} & \textbf{Value}\\
 \hline
 Young's modulus $E_1=E_2$ & $2.0\times10^{11}\,\mathrm{Pa}$\\
 Poisson's ratio $\nu_1=\nu_2$ & $0.30$\\
 Nominal static friction coefficient $\mu_0$ & $0.15$\\
 Sliding friction coefficient $\mu_{\mathrm r}$ & $0.08$\\
 Regularisation velocity $v_{\mathrm{g},1}$ & $10^{-5}\,\mathrm{m/s}$\\
 Transition velocity $v_{\mathrm{g},2}$ & $10^{-2}\,\mathrm{m/s}$\\
 Normal damping, ball-related contacts & $10^{5}\,\mathrm{Ns/m}$\\
 Normal damping, direct cage--race contacts & $1.5\times10^{5}\,\mathrm{Ns/m}$\\
 \hline
 \end{tabular}
\end{table}

\subsubsection{Aggregation of contact loads}
The resulting contact force and moment acting on each body
are obtained by summing the contributions of all active contacts:
\begin{align}
    \mathbf F_{\mathrm c,i}(t)
    &= \sum_{k\in\mathcal C_i(t)} \mathbf F_{i,k}(t),
    \label{eq:contact_force_sum}\\
    \mathbf M_{\mathrm c,i}(t)
    &= \sum_{k\in\mathcal C_i(t)}
    \left[
    \bigl(\mathbf c_{i,k}-\mathbf r_i\bigr)
    \times \mathbf F_{i,k}
    + \mathbf M_{\mathrm{couple},i,k}
    \right].
    \label{eq:contact_moment_sum}
\end{align}
Here, $\mathcal C_i(t)$ denotes the set of active
ball--raceway, ball--cage, and direct cage--race
contacts involving body $i$ at time $t$.
During the simulation, contacts may become active or inactive depending on the relative motion of the joint components. Contact changes can produce force fluctuations even under smooth prescribed motion.

For each contact pair, the contact forces satisfy
$\mathbf F_{1,k}+\mathbf F_{2,k}=\mathbf 0$
when expressed in the same coordinate system.
However, the magnitudes of the contact forces between
a ball and the inner and outer raceways do not necessarily
agree, since the ball is also subjected to inertia and
additional contact forces.

\section{Geometry-Based Contact Detection}\label{sec:contact_detection}

\subsection{Contact geometry and coordinate systems}\label{subsec:contact_geometry}
The joint components are illustrated in Fig.~\ref{fig:joint_exploded}.
The investigated joint is a plunging double-offset
ball-type constant-velocity joint.
The balls are guided by opposing raceways of the
inner and outer races and by the windows of the cage.
For the contact detection, the local raceway
cross-sections are represented by elliptical profiles.
The model considers ball--outer-race, ball--inner-race, ball--cage, cage--inner-race and cage--outer-race contacts. Contact detection is adapted to each interface geometry, while the corresponding contact-law parameters are selected for the respective contact pairing.

For each ball, a local track frame is introduced in addition to the reference frames of the races and the cage. The track frames are circumferentially distributed around the joint axis. The position of a point $\mathbf{x}^{\mathrm{tr}}$ in a local track frame can be expressed in the inertial frame as
\begin{equation}\label{eq:local_transform}
    \mathbf{x}^{I}
    =\mathbf{r}_{\mathrm{race}}^{I}
    +\mathbf{R}_{\mathrm{race}}^{I}
     \bigl(\mathbf{r}_{\mathrm{tr}}^{\mathrm{race}}
     +\mathbf{R}_{\mathrm{tr}}^{\mathrm{race}}\mathbf{x}^{\mathrm{tr}}\bigr).
\end{equation}
Here, $\mathbf{r}_{\mathrm{tr}}^{\mathrm{race}}$ defines the local track-frame offset and $\mathbf{R}_{\mathrm{tr}}^{\mathrm{race}}$ its orientation with respect to the corresponding race. The transformation is applied analogously to contact points on the balls and to the remaining contact pairings. The contact-detection procedure is described without disclosing the dimensions or geometric ratios of the investigated joint.

\subsection{Ball--raceway contacts}\label{subsec:ball_raceway}

The contacts between each ball and the raceways of
the inner and outer races are determined in local
two-dimensional sections (cf. Fig.~2).
This reduces the spatial contact-search problem
to intersections between the circular ball section
and an elliptical raceway profile.
The use of circle--ellipse intersections for
ball--raceway contact detection and contact-point
determination was described in previous
studies~\cite{DanielEtAl2026,Stellmach2026}.
The following description summarises its
application in the present DOJ model.

With $a$ and $b$ denoting the semi-axes of the local raceway section, the ellipse is described by
\begin{equation}\label{eq:ellipse}
    \frac{x^2}{a^2}+\frac{y^2}{b^2}=1.
\end{equation}
The ball section, with radius $R_{\mathrm{b}}$ and centre $(x_{\mathrm{b}},y_{\mathrm{b}})$, is given by
\begin{equation}\label{eq:ball_circle}
    (x-x_{\mathrm{b}})^2+(y-y_{\mathrm{b}})^2=R_{\mathrm{b}}^2.
\end{equation}
To determine the intersection points, the circular
ball section is first parameterised by the angle
$\theta$ measured about the ball centre,
with $x=x_b+R_b\cos\theta$ and
$y=y_b+R_b\sin\theta$.
Introducing the tangent half-angle substitution
$\lambda=\tan(\theta/2)$ yields the rational
parametrisation
\begin{equation}\label{eq:circle_param}
    x=x_{\mathrm{b}}+R_{\mathrm{b}}\frac{1-\lambda^2}{1+\lambda^2},
    \qquad
    y=y_{\mathrm{b}}+R_{\mathrm{b}}\frac{2\lambda}{1+\lambda^2}.
\end{equation}
Substituting these expressions into Eq.~\eqref{eq:ellipse}
yields a fourth-order polynomial in $\lambda$.
The polynomial can be solved analytically using
Ferrari's method~\cite{Girstmair2026}, which potentially offers lower
computational cost but may suffer from numerical
instabilities due to cancellation errors.
In the present implementation, the roots are
therefore determined from the eigenvalues of a
companion matrix, providing a numerically robust
alternative.
Only numerically real roots are retained as
candidate intersection points.
Depending on the geometric configuration, the
procedure identifies no intersection or up to
four intersections.
The latter may represent two potential contact
regions on opposite raceway flanks.
For each ball and each raceway, the contact search allows up to two independent contact locations, which can be active simultaneously on the opposing flanks.

The intersection points define potential contact regions,
from which the approximate contact points are determined.

After the contact points have been determined in the local section,
they are transformed into the three-dimensional inertial frame
according to Eq.~\eqref{eq:local_transform}.
For ball--raceway contacts, the contact normal is calculated
from the ball centre $\mathbf{r}_{\mathrm b}$ and the
raceway-side contact point $\mathbf{c}_{\mathrm r}$ as
\begin{equation}\label{eq:track_normal}
    \mathbf{n}_{\mathrm{b}}=\frac{\mathbf{c}_{\mathrm{r}}-\mathbf{r}_{\mathrm{b}}}{\|\mathbf{c}_{\mathrm{r}}-\mathbf{r}_{\mathrm{b}}\|},\qquad\mathbf{n}_{\mathrm{r}}=-\mathbf{n}_{\mathrm{b}}.
\end{equation}
The distance between the corresponding contact points
is used to determine the local penetration depth.
The contact calculation is performed separately for
the inner and outer raceways of each ball.

\begin{figure}[h]
    \centering
    \includegraphics[width=0.58\linewidth]{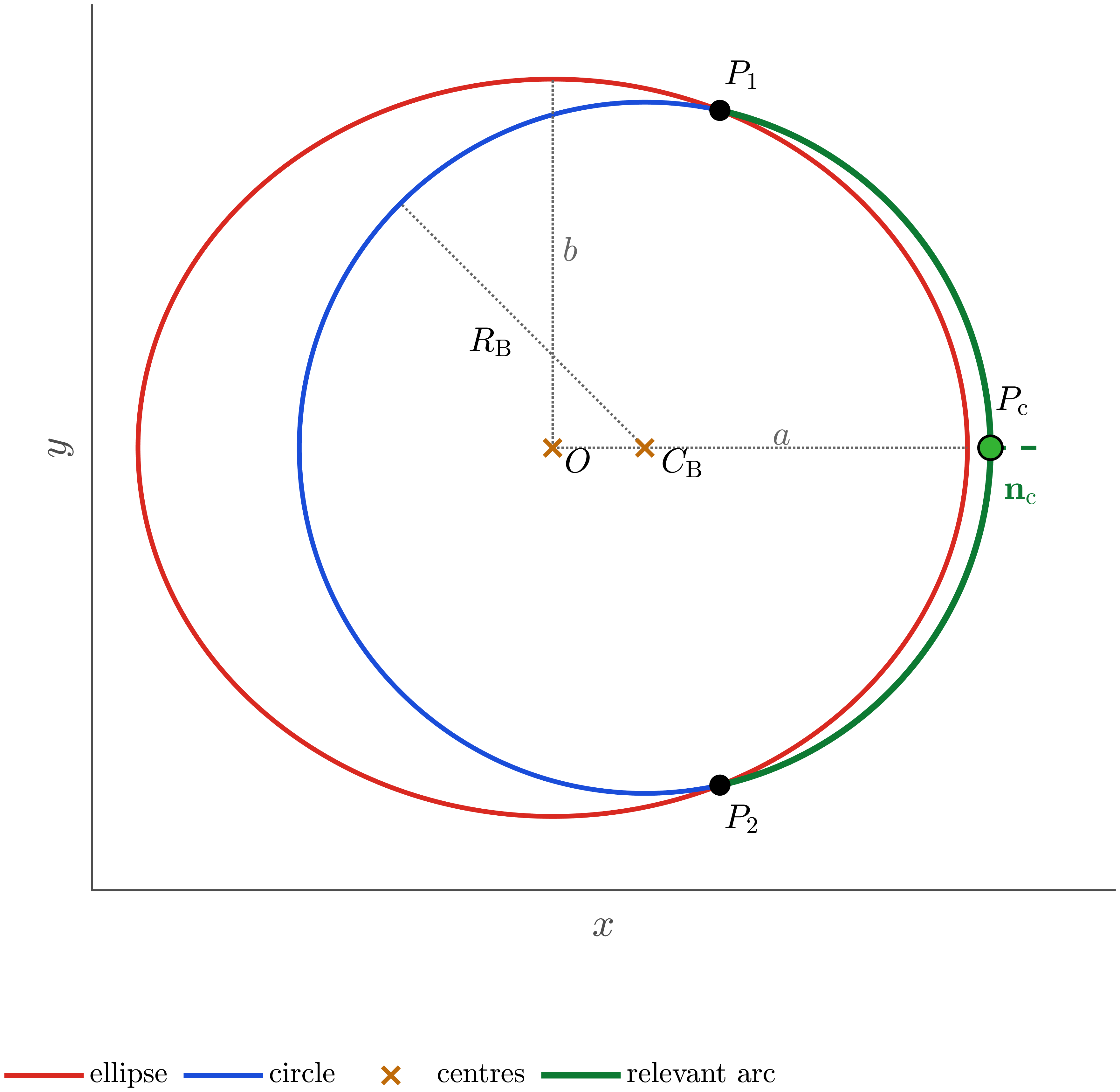}
    \caption{Schematic circle--ellipse construction used for ball--raceway
    contact detection. The intersections $P_1$ and $P_2$ identify a
    candidate overlap region; the highlighted arc and $P_{\mathrm c}$
    illustrate the approximate contact construction. The implemented
    raceway-side location uses an intermediate angular direction and
    $\mathbf n_{\mathrm c}$ denotes the ball-side normal. The
    illustration is schematic and not to scale.}
    \label{fig:circle_ellipse_detection}
\end{figure}

\subsubsection{Polynomial representation and representative contact locations}
Introducing $A=x_{\mathrm b}+R_{\mathrm b}$ and
$B=x_{\mathrm b}-R_{\mathrm b}$, substitution of
Eq.~\eqref{eq:circle_param} into Eq.~\eqref{eq:ellipse}
yields
\begin{equation}\label{eq:quartic_poly}
    c_4\lambda^4+c_3\lambda^3+c_2\lambda^2+c_1\lambda+c_0=0,
\end{equation}
with the coefficients
\begin{equation}\label{eq:quartic_coefficients}
\begin{aligned}
    c_4&=\frac{B^2}{a^2}+\frac{y_{\mathrm b}^2}{b^2}-1,
    &c_3&=c_1=\frac{4y_{\mathrm b}R_{\mathrm b}}{b^2},\\
    c_2&=\frac{2AB}{a^2}+\frac{4R_{\mathrm b}^2+2y_{\mathrm b}^2}{b^2}-2,
    &c_0&=\frac{A^2}{a^2}+\frac{y_{\mathrm b}^2}{b^2}-1.
\end{aligned}
\end{equation}

The calculated intersection points are used to determine
an approximate contact point. For each selected pair of
intersections, an intermediate polar angle $\phi$ is
calculated. The corresponding point on the elliptical
raceway is obtained from
\begin{equation}\label{eq:ellipse_polar_point}
    \mathbf c_{\mathrm r}^{\mathrm{sec}}(\phi)
    =\frac{1}{\sqrt{\cos^2\phi/a^2+\sin^2\phi/b^2}}
      \begin{bmatrix}\cos\phi\\\sin\phi\end{bmatrix}.
\end{equation}
The polar angles of the intersection points are mapped to
$[0,2\pi)$, and their arithmetic mean is calculated for each
selected pair. The resulting angle is checked against the
corresponding raceway section.

With $\mathbf b^{\mathrm{sec}}$ denoting the ball-centre position
in the local section, the corresponding contact point on the
ball is calculated along the direction towards the raceway
contact point
\begin{equation}\label{eq:ball_side_point}
    \mathbf c_{\mathrm b}^{\mathrm{sec}}
    =\mathbf b^{\mathrm{sec}}+R_{\mathrm b}
     \frac{\mathbf c_{\mathrm r}^{\mathrm{sec}}-\mathbf b^{\mathrm{sec}}}
          {\|\mathbf c_{\mathrm r}^{\mathrm{sec}}-\mathbf b^{\mathrm{sec}}\|}.
\end{equation}
The calculated contact points are used to determine the contact normal and the local penetration depth. The representative contact construction avoids an iterative closest-point search within each section. Because the location is an approximation rather than the exact minimum-distance pair of the two profiles, the calculated penetration and force may be affected by the local curvature and the selected overlap region.

\subsection{Ball--cage contacts}\label{subsec:ball_cage}
The geometric contact-search approach for ball--cage
window interactions follows the principles presented
by Marter et al.~\cite{Marter2020} and is applied
to the cage-window geometry of the investigated DOJ. In the present model, the ball position is transformed into the cage-fixed coordinate system and subsequently into the local coordinate system of the corresponding cage window. The contact detection distinguishes between circumferential and axial window boundaries. In both directions, the ball position is evaluated with respect to the available clearance. If a boundary is reached or exceeded, contact points on the planar window surface and the spherical ball surface are determined. The distance between these points is used to calculate the local penetration depth. Up to two contact contributions are considered for each ball. The calculated contact points are then transformed into the inertial coordinate system for the subsequent contact-force calculation.

\subsection{Cage--race contacts}\label{subsec:cage_races}
In addition to the ball contacts, direct interactions between the cage and the inner and outer races are included. For cage--inner-race interaction, candidate contacts are evaluated at circumferentially distributed cage sections. The local geometry is represented through circular cross-sections, and admissible angular regions restrict the potential points to the respective cage and race surfaces. The contact points are then transformed into the inertial frame.

For cage--outer-race interaction, the spatial search is reduced through a series of axial sections of the cage geometry. At each considered section, the intersection between a plane attached to the cage and a cylindrical surface of the outer race leads, in general, to an elliptical contour. The local cage contour is represented by a circle. Potential contact points are thus identified using the circle--ellipse intersection routine also employed for the ball--raceway contacts. The evaluated section positions follow the prescribed cage contour, including the local variation of its radius. The evaluated axial sections are selected according
to the cage geometry to capture the relevant
potential contact regions.

\subsection{Coupling with the time-domain simulation}
\label{subsec:workflow}

During time integration, the contact detection and force
evaluation are performed for the current positions and
velocities of the joint components.
The resulting normal and tangential contact forces
and spin-friction moments are summed for each
body and included in the generalised force vector
$\mathbf{F}_{\mathrm{ext}}$ of Eq.~\eqref{eq:motion}.
The resulting motion changes the active contact
configuration and consequently the internal load
transmission.

This interaction is particularly important for cage
guidance.
Contacts at axial cage-window boundaries may become
active while the circumferential boundaries remain
unloaded.
Direct cage--race contacts can provide additional
load paths depending on the instantaneous positions
of the joint components.

The geometry-based contact detection allows the
contact forces to be calculated directly from the
relative positions of the joint components without
requiring a surface mesh.
This avoids repeated proximity searches among discretised surface elements and reduces the geometric work required at each contact evaluation. The benefit is particularly relevant during time integration, where the contacting partners and contact locations may change at each step. In return, local deformations are represented through force laws rather than resolved as three-dimensional stress fields. The approach therefore targets global joint motion and transmitted loads, whereas local stress distributions would require a separate contact-mechanics or finite-element analysis.

\section{Numerical Setup and Consistency Assessment}\label{sec:numerical_assessment}
\subsection{Operating conditions}\label{subsec:operating_condition}

Table~\ref{tab:operating_cases} summarises the prescribed conditions. Rotation and transmitted torque are applied through gradual ramps. The torque ramp overlaps the beginning of articulation and reaches its target of $750\,\mathrm{Nm}$ at approximately $t=1.5\,\mathrm{s}$ in the reference case. The common evaluation interval therefore includes the final part of the torque ramp. For illustration, an axle-shaft speed of $95\,\mathrm{rad/s}$ corresponds to approximately $110\,\mathrm{km/h}$ for a wheel with $0.32\,\mathrm{m}$ effective rolling radius, neglecting tire slip. The torque of $750\,\mathrm{Nm}$ represents a plausible high-load condition of a performance passenger car, not a specific driving or test cycle. The $5\,\mathrm{Hz}$ periodic inclination is a prescribed dynamic excitation, not a representative steering manoeuvre.

\begin{table}[htbp]
\centering
\caption{Common operating conditions and imposed articulation profiles.}
\label{tab:operating_cases}
\small
\begin{tabular}{p{0.43\linewidth}p{0.43\linewidth}}
\hline
\textbf{Quantity} & \textbf{Value or condition}\\
\hline
Number of balls & 8\\
Rotation $\Omega_{\mathrm{rot}}$ & Ramp to $95\,\mathrm{rad/s}$\\
Transmitted torque $T$ & Ramp to $750\,\mathrm{Nm}$\\
Articulation amplitude, constant profile & $0.09$, $0.18$, $0.27\,\mathrm{rad}$\\
Articulation amplitude, periodic profile & $0.09$, $0.18$, $0.27\,\mathrm{rad}$\\
Outer-race inclination & Fixed\\
Relative axial displacement & Elastically restrained by the articulation coupling\\
Constant-articulation case & Inclination ramp, then fixed angle\\
Periodic-articulation case & Sinusoidal, $f_{\mathrm{art}}=5\,\mathrm{Hz}$\\
\hline
\end{tabular}
\end{table}

Both prescribed articulation profiles are evaluated at three amplitudes (Table~\ref{tab:operating_cases}), with the remaining model and operating parameters kept unchanged.

The $0.09\,\mathrm{rad}$ simulations serve as the
reference cases. The temporal-resolution assessment
in Section~\ref{subsec:temporal_sensitivity}
is restricted to the reference case under constant
articulation. The additional amplitude simulations
were stored at a finer output interval of
$0.1\,\mathrm{ms}$, but their comparative
statistics are evaluated on the common
$1\,\mathrm{ms}$ output grid.

The reference simulations use ODE23t with absolute and relative tolerances of $10^{-5}$ and a maximum integration step of $10^{-6}\,\mathrm{s}$. Results are stored over $t=0$--$2\,\mathrm{s}$; the common comparison window is $W=[1.4,2.0]\,\mathrm{s}$ and the common output grid is $1\,\mathrm{ms}$. The window includes the final portion of the constant-articulation ramp. Values extracted at these instants may miss shorter force peaks.

\subsection{Kinematic consistency assessment}\label{sec:verification}

The orientation of the contact-guided cage is compared with the ideal angular-bisector condition~\cite{SeherrThoss2006,Marter2020}. The signed inner-race and cage inclination angles $\alpha_{\mathrm{IR}}$ and $\alpha_{\mathrm{CA}}$ are extracted using the same inertial $x$-axis convention. The reference cage angle and its signed deviation are
\begin{align}
    \alpha_{\mathrm{CA,ideal}}(t)&=\tfrac12\alpha_{\mathrm{IR}}(t),\label{eq:ideal_cage_inclination}\\
    \varepsilon_\alpha(t)&=\alpha_{\mathrm{CA}}(t)-\tfrac12\alpha_{\mathrm{IR}}(t).\label{eq:cage_error}
\end{align}
This angular difference is defined even at zero articulation. It describes cage orientation, not the angular transmission error of the joint.

\begin{figure}[htbp]
    \centering
    \includegraphics[width=0.81\linewidth]{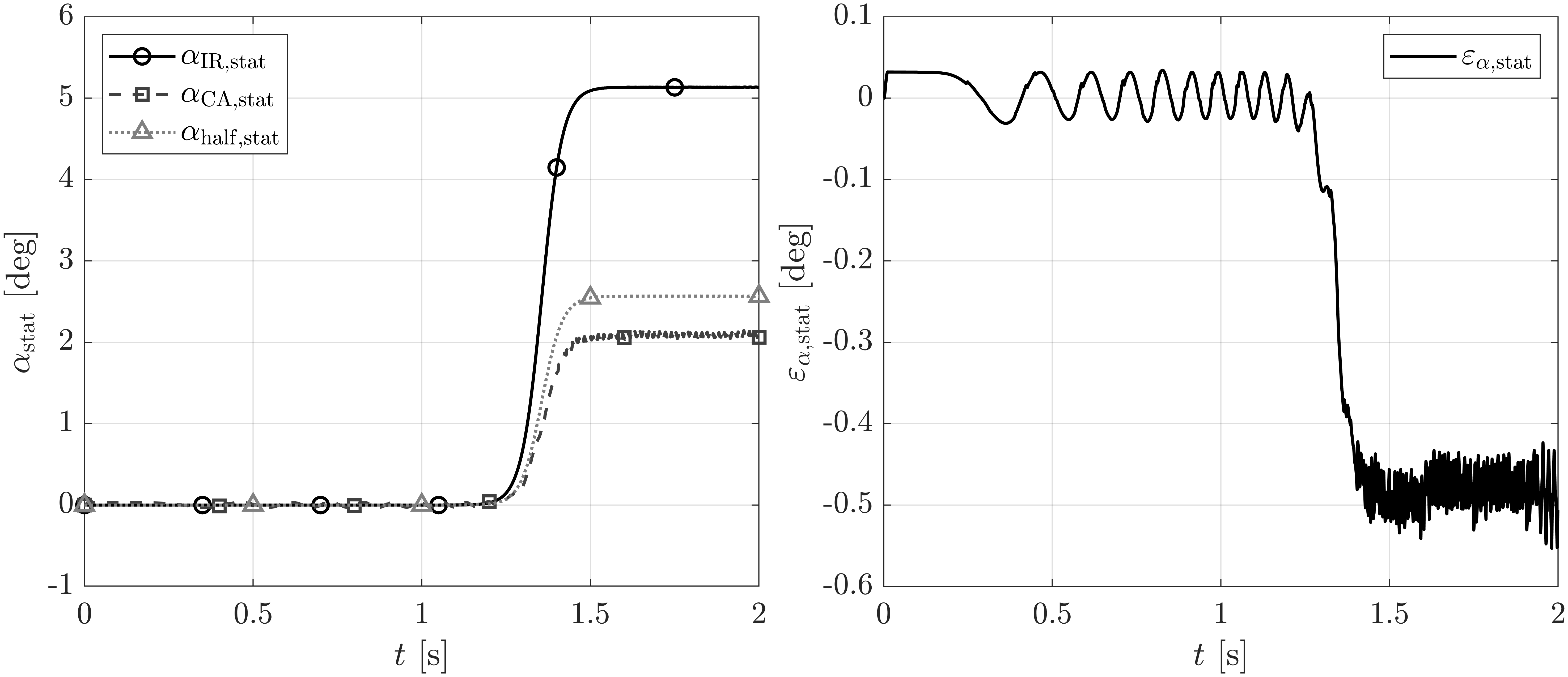}\\[1mm]
    \includegraphics[width=0.81\linewidth]{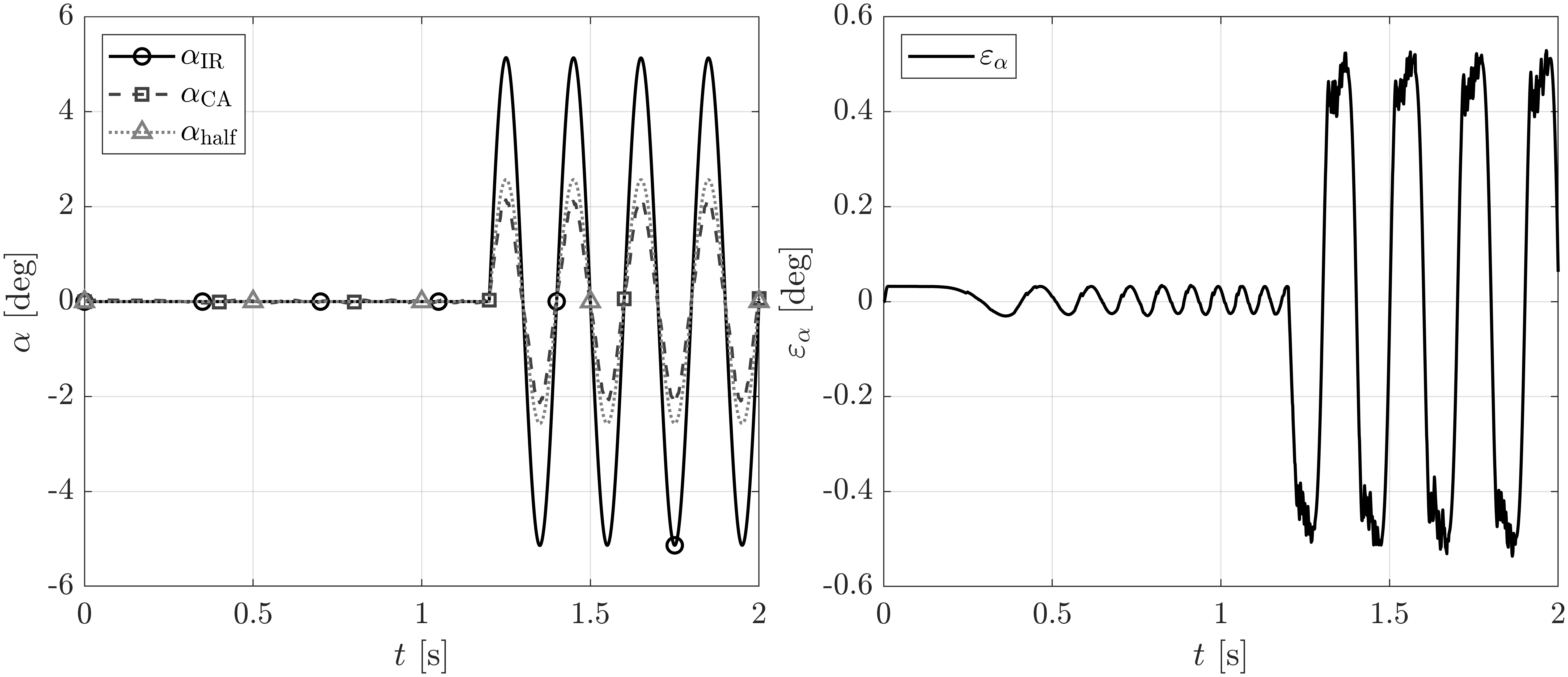}
    \caption{Inner-race inclination, cage inclination, ideal bisector angle and signed deviation in degrees. Upper panels show constant articulation after the ramp, and lower panels show periodic articulation. The joint continues rotating in both cases.}
    \label{fig:cage_kinematics}
\end{figure}

In the constant-articulation interval $t=1.6$--$2.0\,\mathrm{s}$, the mean inner-race and cage angles in Fig.~\ref{fig:cage_kinematics} are $5.134^\circ$ and $2.087^\circ$. The ideal cage angle is $2.567^\circ$, giving a mean signed deviation of $\overline{\varepsilon}_\alpha=-0.480^\circ$. The discrepancy persists after the articulation ramp, so a time-varying prescribed angle is not necessary for this effect. Under periodic articulation, $\varepsilon_\alpha$ ranges from $-0.536^\circ$ to $0.529^\circ$ over $t=1.4$--$2.0\,\mathrm{s}$, with an RMS of $0.418^\circ$.

The cage orientation is determined by contact-dependent guidance rather than enforced bisector kinematics. Clearance, compliant contacts and alternating cage-window engagement are possible influences, consistent with earlier studies of clearance and contact effects~\cite{IchikawaWatanabe1996,Valentini2014,Marter2020}. Their separate contributions cannot be identified from the reference simulations alone. The cage contact forces evaluated in Section~\ref{subsec:cage_contact_results} provide direct information on the associated guiding loads.

\subsection{Sensitivity to temporal resolution}\label{subsec:temporal_sensitivity}

The temporal resolution was examined separately for the constant-articulation case. The four simulations were configured with unchanged model parameters, prescribed loading and integration tolerances. In reference case A, the maximum integration step was $10^{-6}\,\mathrm{s}$ and the output interval was $1\,\mathrm{ms}$. Case B retained the same integration-step limit but stored the output every $0.1\,\mathrm{ms}$. Cases C and D maintained the $0.1\,\mathrm{ms}$ output interval while reducing the maximum integration step to $5\times10^{-7}\,\mathrm{s}$ and $2.5\times10^{-7}\,\mathrm{s}$, respectively. The comparison therefore distinguishes output sampling (A versus B) from the influence of the maximum integration step (B--D). No corresponding step-size study was performed for periodic articulation.

The main quantities are summarised in Table~\ref{tab:temporal_sensitivity}. The load shares and time-averaged forces are evaluated over $W=[1.4,2.0]\,\mathrm{s}$ using the geometrically fixed flank assignment and compressive normal-force components. The $99$th percentiles also refer to this interval, whereas the reported sampled peaks are searched over the complete $0$--$2\,\mathrm{s}$ simulation. The total raceway normal forces denote scalar sums of the two compressive flank loads, not magnitudes of vector resultants.

\begin{table}[htbp]
 \centering
 \caption{Temporal-resolution sensitivity of the reference case.
 Case A uses a $1\,\mathrm{ms}$ output interval, whereas
 B--D use $0.1\,\mathrm{ms}$. Load shares, means and
 $99$th percentiles refer to $W=[1.4,2.0]\,\mathrm{s}$;
 sampled peaks refer to $0$--$2\,\mathrm{s}$.}
 \label{tab:temporal_sensitivity}
 \small
 \setlength{\tabcolsep}{3.5pt}
 \begin{tabular}{p{0.42\linewidth}rrrr}
 \hline
 \textbf{Quantity} & \textbf{A} & \textbf{B} & \textbf{C} & \textbf{D}\\
 \hline
 Output interval [$\mathrm{ms}$] & 1.0 & 0.1 & 0.1 & 0.1\\
 Max. integration step [$\mu\mathrm{s}$] & 1.00 & 1.00 & 0.50 & 0.25\\
 Outer flank 1 share [$\%$] & 87.92 & 87.88 & 87.75 & 87.77\\
 Inner flank 1 share [$\%$] & 14.84 & 14.76 & 14.80 & 14.80\\
 Mean outer load sum [kN] & 8.27 & 8.27 & 8.13 & 8.18\\
 Mean inner load sum [kN] & 8.42 & 8.41 & 8.28 & 8.32\\
 Cage inclination, RMS [$^\circ$] & 2.06 & 2.06 & 2.06 & 2.06\\
 Outer flank 1 peak [kN] & 18.87 & 19.51 & 18.49 & 16.70\\
 Inner flank 2 peak [kN] & 18.97 & 19.48 & 18.35 & 16.29\\
 Outer load sum, $P_{99}$ [kN] & 17.75 & 17.71 & 17.14 & 16.99\\
 Cage-force resultant, $P_{99}$ [kN] & 1.97 & 2.04 & 1.88 & 1.65\\
 \hline
 \end{tabular}
\end{table}

At common $1\,\mathrm{ms}$ instants, cases A and B give practically identical histories. The largest sampled outer-raceway flank-1 force is $18.87\,\mathrm{kN}$ in A and $19.51\,\mathrm{kN}$ in B, reflecting shorter peaks resolved by the finer output sampling. With the output interval fixed, the dominant sampled peaks decrease from B to D (outer flank 1: $19.508$ to $16.701\,\mathrm{kN}$; inner flank 2: $19.475$ to $16.293\,\mathrm{kN}$). However, the peak values do not establish an asymptotic convergence rate, and not all transient reactions vary monotonically with the step limit.

In contrast, the integrated load shares vary little over B--D. Between C and D, both integrated flank shares change by less than $0.1$ percentage points and both mean total compressive normal forces by less than $1\,\%$. The dominant load path and the occurrence of simultaneous flank engagement are preserved. The time-weighted fractions with both flanks appreciably loaded range from $46.83$ to $47.22\,\%$ at the outer race and from $77.40$ to $79.38\,\%$ at the inner race. Table~\ref{tab:angle_extension} instead gives sample-count fractions on the common $1\,\mathrm{ms}$ grid. The cage inclination is also nearly unchanged in RMS. These integral and global measures show low step-size sensitivity over the tested range, without establishing asymptotic convergence; instantaneous contact-force peaks remain more sensitive.

The model uses a compliant Hertz-type force law, $|f_{\mathrm{N,el}}|\propto\delta^{3/2}$, so small differences in computed penetration and contact-switching times can produce comparatively large differences in instantaneous forces. Finer integration may reduce overshoot during contact engagement, but a direct penetration-error analysis was not performed. Pointwise force histories also do not show systematic convergence: for example, the relative RMS difference in the outer-raceway total normal force is $15.1\,\%$ for B--C and $16.3\,\%$ for C--D, using the common $0.1\,\mathrm{ms}$ time grid. These deviations can include shifts in the timing of local contact events. Together with the representative curvature radii, phenomenological damping and the absence of resolved local deformation, this limits the interpretation of exact peak amplitudes. The present sensitivity assessment supports the dominant contact configurations, force order of magnitude and integrated load distribution, but does not establish step-size-independent instantaneous peaks or local contact stresses.

\subsection{Analytical load-scale comparisons}\label{subsec:analytical_load_checks}

Two scalar references are used to assess the force and moment scales
predicted by the multibody model. They are equilibrium-based comparisons
rather than an experimental validation of the local contact law.

For nearly straight operation, a simplified equal-load-sharing estimate
for the normal force on ball $i$ is
\begin{equation}\label{eq:quasistatic_ball_reference}
 F_{\mathrm{qs},i}(t)=
 \frac{T_{\mathrm{in}}(t)}{n_{\mathrm b}\,r_{\mathrm p,i}(t)\cos\psi_i(t)},
 \qquad n_{\mathrm b}=8,
\end{equation}
where $r_{\mathrm p,i}$ denotes the instantaneous radial distance
of the ball centre from the inner-race shaft axis and
$\cos\psi_i$ is the compressive-force-weighted magnitude of the
projection of the inner-raceway contact normal onto the local
circumferential direction. The estimate assumes equal sharing
of the applied torque among the eight balls. During the nearly
straight part of the torque ramp ($t=0.6$--$1.17\,\mathrm{s}$,
$|\alpha_{\mathrm{IR}}|<0.08^\circ$), the ratio of the summed
compressive inner-raceway normal load to Eq.~\eqref{eq:quasistatic_ball_reference}
has mean $1.006$ and standard deviation $0.002$ across
$4568$ ball--time samples. The input torque $T_{\mathrm{in}}(t)$
is taken from the applied torque element at each instant,
rather than replaced by the nominal $750\,\mathrm{Nm}$.
The agreement supports the quasistatic torque-to-normal-load
scale under the equal-sharing approximation but does not
independently determine the contact stiffness or penetration.

For the secondary moment, the contact moment
$\mathbf M_{\mathrm{c,IR}}$ about the inner-race TO marker is
projected onto the instantaneous shaft direction
$\mathbf e_{\mathrm{IR}}(t)$:
\begin{align}
 T_{\mathrm{c,IR}}(t)&=-\mathbf M_{\mathrm{c,IR}}(t)
 \cdot\mathbf e_{\mathrm{IR}}(t),\label{eq:shaft_torque_projection}\\
 M_{\perp}(t)&=
 \bigl\|\mathbf M_{\mathrm{c,IR}}(t)
 -\bigl(\mathbf M_{\mathrm{c,IR}}(t)\cdot
 \mathbf e_{\mathrm{IR}}(t)\bigr)\,
 \mathbf e_{\mathrm{IR}}(t)\bigr\|.\label{eq:perpendicular_moment}
\end{align}
The idealised constant-velocity-joint secondary-moment scale,
applicable to the bending component in the plane containing both
shaft axes in the frictionless idealisation, is taken
as~\cite{SeherrThoss2006,Serveto2008}
\begin{equation}\label{eq:ideal_secondary_moment_scale}
 M_{\mathrm{sec,ideal}}(t)=T_{\mathrm{in}}(t)
 \tan\!\left(\frac{|\alpha_{\mathrm{IR}}(t)|}{2}\right).
\end{equation}
The contact and coupling elements act at different inner-race markers.
Their moments are therefore referred to the same contact marker $C$
before comparison. If $B$ denotes the coupling TO marker, the
coupling moment expressed at $C$ is
\begin{equation}\label{eq:coupling_moment_shift}
 \mathbf M_{\mathrm{b,IR}}^{C} =
 \mathbf M_{\mathrm{b,IR}}^{B}+
 (\mathbf r_B-\mathbf r_C)\times\mathbf F_{\mathrm{b,IR}}.
\end{equation}
All vectors are represented in ISYS, and the marker offset follows
from the prescribed EMD model. The coupling transverse moment
$M_{\mathrm b,\perp}$ is defined by the orthogonal projection
of $\mathbf M_{\mathrm{b,IR}}^{C}$ onto the plane normal to
$\mathbf e_{\mathrm{IR}}$, analogously to Eq.~\eqref{eq:perpendicular_moment}.
It is the compliant support's bending-moment contribution, not
an ideal isolated secondary couple. The coupling rotation about the
inner-race shaft axis is free, and its moment component about that
axis is consequently negligible in the stored results.

All moment statistics in Table~\ref{tab:analytic_reference_moments}
use the common $1\,\mathrm{ms}$ grid over $W=[1.4,2.0]\,\mathrm{s}$.
For periodic articulation, the time-dependent inclination is
retained in Eq.~\eqref{eq:ideal_secondary_moment_scale}; the
RMS values are formed before taking ratios.

\begin{table}[htbp]
 \centering
 \caption{Shaft-axis torque consistency and transverse moment comparison for
 the contact load, the separately evaluated elastic coupling and the
 idealised CVJ moment scale. All moments are expressed about the inner-race
 contact reference marker. The reference ratio
 $R_{\mathrm b}=\operatorname{RMS}(M_{\mathrm b,\perp})/
 \operatorname{RMS}(M_{\mathrm{sec,ideal}})$ is a comparison of scales,
 not a validation error.}
 \label{tab:analytic_reference_moments}
 \footnotesize
 \setlength{\tabcolsep}{3.3pt}
 \begin{tabular}{llrrrrr}
 \toprule
 $|\alpha|$ & Profile & $R_T$ & $M_{\mathrm{c},\perp}$ & $M_{\mathrm b,\perp}$ & $M_{\mathrm{sec,ideal}}$ & $R_{\mathrm b}$ \\
 \mbox{[$^\circ$]} & & [--] & [Nm] & [Nm] & [Nm] & [--] \\
 \midrule
 $5.16^\circ$ & Constant & 0.996 & 62.4 & 38.3 & 33.1 & 1.16 \\
 $5.16^\circ$ & Periodic & 0.998 & 49.5 & 34.6 & 23.6 & 1.46 \\
 $10.31^\circ$ & Constant & 0.984 & 127.4 & 53.9 & 66.5 & 0.81 \\
 $10.31^\circ$ & Periodic & 0.992 & 93.5 & 51.9 & 47.4 & 1.10 \\
 $15.47^\circ$ & Constant & 0.965 & 154.3 & 59.1 & 100.2 & 0.59 \\
 $15.47^\circ$ & Periodic & 0.982 & 118.9 & 49.4 & 71.3 & 0.69 \\
 \bottomrule
 \end{tabular}
 \par\vspace{2pt}\raggedright\footnotesize
 Moment columns report RMS values over $W=[1.4,2.0]$ s. Here
 $R_T=|\overline{T}_{\mathrm{c,IR}}|/\overline{T}_{\mathrm{in}}$.
\end{table}

The contact torque projected onto the instantaneous shaft axis differs
in mean magnitude from the applied torque by about $0.2$--$3.6\,\%$.
The transverse contact-moment RMS exceeds the idealised
$T_{\mathrm{in}}\tan(|\alpha_{\mathrm{IR}}|/2)$ scale by a factor of
$1.54$--$2.10$. The separately evaluated elastic coupling has a
transverse RMS of $0.59$--$1.46$ times the same scale
(Table~\ref{tab:analytic_reference_moments}). These RMS magnitudes
describe the overall bending load and do not provide a signed,
direction-specific comparison with the idealised secondary couple.
The elastic coupling, marker locations, inertia and time-dependent
articulation all enter the model's moment balance. Consequently,
the ratios are used as load-scale indicators, not as errors of a
quantitatively validated secondary-moment prediction.

For a direction-resolved comparison under constant articulation,
let $\mathbf e_{\mathrm{out}}$ denote the fixed outer-race shaft axis.
The unit normal $\mathbf e_n$ to the plane of the two shaft axes is
chosen with a positive inertial $x$-component; the in-plane transverse
direction follows as
\begin{equation}\label{eq:shaft_plane_direction}
 \mathbf e_n=\frac{\mathbf e_{\mathrm{out}}\times\mathbf e_{\mathrm{IR}}}
 {\|\mathbf e_{\mathrm{out}}\times\mathbf e_{\mathrm{IR}}\|},
 \qquad \mathbf e_p=\mathbf e_{\mathrm{IR}}\times\mathbf e_n.
\end{equation}
The signed in-plane moments are defined by
$M_{\mathrm{b,in}}=\mathbf M_{\mathrm{b,IR}}^C\cdot\mathbf e_p$,
$M_{\mathrm{c,in}}=\mathbf M_{\mathrm{c,IR}}\cdot\mathbf e_p$ and
$M_{\mathrm{app,in}}=\mathbf M_{\mathrm{app}}\cdot\mathbf e_p$.
They are evaluated over $t=1.6$--$2.0\,\mathrm{s}$, after the torque
and constant-articulation ramps, on the common $1\,\mathrm{ms}$ grid.

\begin{table}[htbp]
 \centering
 \caption{Signed mean moment components in the plane of the two shaft axes
 for constant articulation ($t=1.6$--$2.0\,\mathrm{s}$). The idealised
 magnitude is a reference, not a component of the moment balance.
 The residual is the mean of
 $M_{\mathrm{c,in}}+M_{\mathrm{b,in}}+M_{\mathrm{app,in}}$.
 All simulated moments are referred to the inner-race contact marker.}
 \label{tab:signed_plane_moment_balance}
 \footnotesize
 \setlength{\tabcolsep}{4pt}
 \begin{tabular}{lrrrrrr}
 \toprule
 $\overline{\alpha}_{\mathrm{IR}}$ & $\overline{M}_{\mathrm{sec,ideal}}$ &
 $\overline{M}_{\mathrm{c,in}}$ & $\overline{M}_{\mathrm{b,in}}$ &
 $\overline{M}_{\mathrm{app,in}}$ & $\overline{\Delta M}_{\mathrm{in}}$ &
 $R_{\mathrm{b,in}}$ \\
 \mbox{[$^\circ$]} & [Nm] & [Nm] & [Nm] & [Nm] & [Nm] & [--] \\
 \midrule
 5.13  & 33.6  & $-50.7$ & $-15.8$ & $+67.1$  & $+0.60$ & 0.47 \\
 10.29 & 67.5  & $-119.5$ & $-13.9$ & $+133.9$ & $+0.61$ & 0.21 \\
 15.46 & 101.8 & $-153.0$ & $-48.2$ & $+199.9$ & $-1.34$ & 0.47 \\
 \bottomrule
 \end{tabular}
 \par\vspace{2pt}\raggedright\footnotesize
 $R_{\mathrm{b,in}}=|\overline{M}_{\mathrm{b,in}}|/
 \overline{M}_{\mathrm{sec,ideal}}$.
\end{table}

The signed in-plane coupling-moment magnitude amounts to $0.47$,
$0.21$ and $0.47$ times the idealised reference at the three
constant angles (Table~\ref{tab:signed_plane_moment_balance}).
Thus the agreement of some transverse RMS \emph{magnitudes} in
Table~\ref{tab:analytic_reference_moments} does not imply agreement
with the theoretical in-plane secondary-moment component.
The applied torque also has an in-plane projection with respect to
the tilted inner-race axis; its mean is approximately $67$, $134$
and $200\,\mathrm{Nm}$. Including this contribution, the signed
mean moment sums of contact, coupling and applied torque are
$+0.60$, $+0.61$ and $-1.34\,\mathrm{Nm}$, respectively.
The near-cancellation supports the internal moment-balance
consistency of the exported force elements; remaining differences
can involve inertial and other model contributions. It is not an
independent verification of the ideal secondary-couple law or of
the contact model.

\section{Numerical Results and Discussion}\label{sec:numerical_results}

Unless otherwise stated, Sec.~\ref{subsec:ball_raceway_results}--Sec.~\ref{subsec:bending_moment_results}
present the reference simulations at a prescribed
articulation amplitude of $0.09\,\mathrm{rad}$.
The influence of larger articulation amplitudes
is examined separately in Sec.~\ref{subsec:angle_dependence}.

\subsection{Flank-Resolved Ball--Raceway Loading}\label{subsec:ball_raceway_results}
\subsubsection{Geometric flank identification}\label{subsubsec:flank_load_sharing}

Each ball can contact two opposing regions of either elliptical raceway. The contact locations are expressed in the corresponding race-fixed track frames. For the selected track, the sign of the local transverse coordinate $x_{\mathrm{tr}}$ defines the two geometric flanks:
\begin{equation}\label{eq:flank_assignment}
 \text{flank 1}\colon x_{\mathrm{tr}}<0,
 \qquad \text{flank 2}\colon x_{\mathrm{tr}}>0.
\end{equation}
The same convention applies independently to the inner and outer raceway.

Using the force $\mathbf F_{R,j}$ acting on the ball and the corresponding unit normal $\mathbf n_{R,j}$, the compressive normal-force magnitude at geometric flank $j$ of raceway $R\in\{\mathrm{OR},\mathrm{IR}\}$ is
\begin{equation}\label{eq:compressive_normal_load}
 F^{\mathrm{comp}}_{\mathrm{N},Rj}(t)=
 \max\bigl(0,-\mathbf F_{R,j}(t)\cdot\mathbf n_{R,j}(t)\bigr).
\end{equation}
This definition excludes any short tensile contribution from the signed damping law when classifying a load-bearing contact. Both flanks are called \emph{appreciably loaded} when each compressive force exceeds $0.1\,\mathrm{kN}$. The threshold concerns the post-processing only, not activation of the simulated contact.

The instantaneous fraction of flank 1 and its load-integrated counterpart over $W$ are
\begin{align}
 s_{R,1}(t)&=\frac{F^{\mathrm{comp}}_{\mathrm N,R1}(t)}
 {F^{\mathrm{comp}}_{\mathrm N,R1}(t)+F^{\mathrm{comp}}_{\mathrm N,R2}(t)},\label{eq:flank_share}\\
 \eta_{R,1}&=\frac{\int_W F^{\mathrm{comp}}_{\mathrm N,R1}(t)\,\mathrm{d}t}
 {\int_W\bigl(F^{\mathrm{comp}}_{\mathrm N,R1}(t)+F^{\mathrm{comp}}_{\mathrm N,R2}(t)\bigr)\,\mathrm{d}t}.\label{eq:integrated_flank_share}
\end{align}
The instantaneous fraction $s_{R,1}$ is evaluated only when the sum of the two compressive normal forces exceeds $0.1\,\mathrm{kN}$. The time integrals in $\eta_{R,1}$ are evaluated by the trapezoidal rule using the stored $1\,\mathrm{ms}$ samples. The resulting force--time shares describe the distribution of compressive loading over $W$, not contact stress, energy dissipation or fatigue damage.

\subsubsection{Load distribution and mechanical interpretation}\label{subsubsec:flank_results}

\begin{figure}[htbp]
 \centering
 \includegraphics[width=0.9\linewidth]{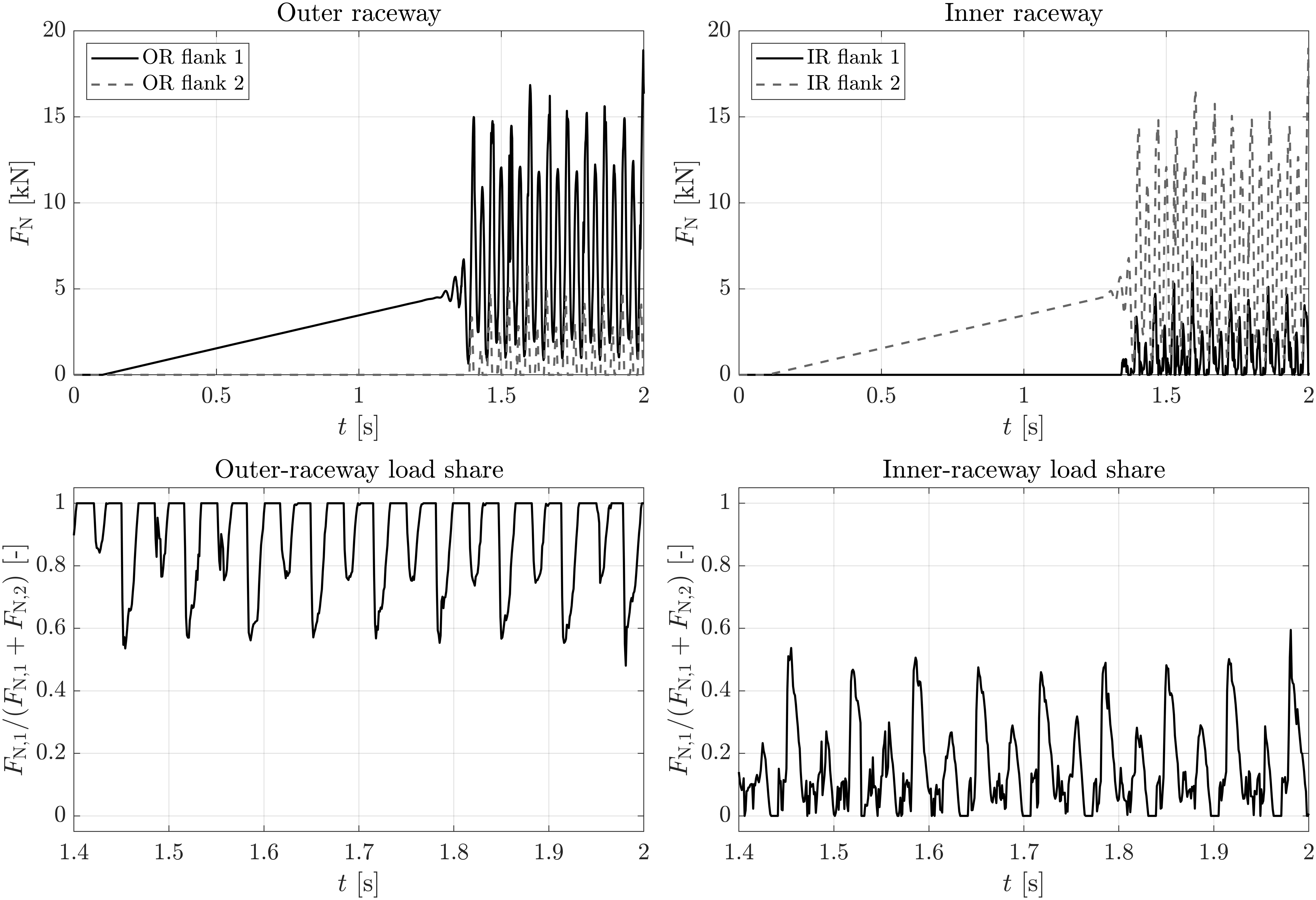}\\[1mm]
 \includegraphics[width=0.9\linewidth]{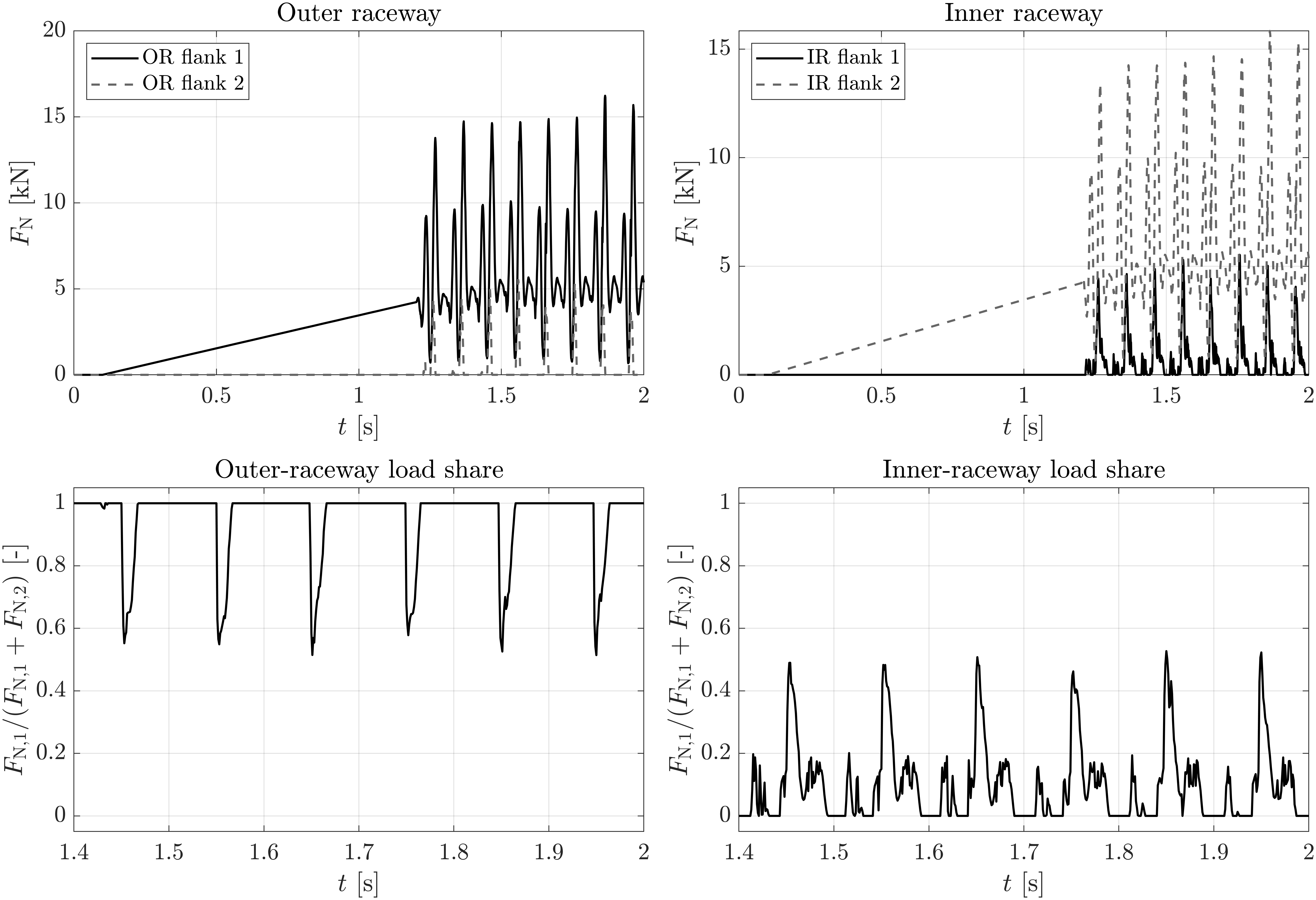}
 \caption{Compressive normal forces at the geometrically identified raceway flanks of ball 1 (full $0$--$2\,\mathrm{s}$ histories). The lower panels show the instantaneous flank-1 share $s_{R,1}$ over $W=[1.4,2.0]\,\mathrm{s}$. Constant articulation is shown above and periodic articulation below.}
 \label{fig:raceway_flanks}
\end{figure}

Fig.~\ref{fig:raceway_flanks} shows the compressive forces and their instantaneous division between the two geometrically fixed flanks in both operating cases. During the torque ramp, the dominant load is carried by outer-raceway flank 1 and inner-raceway flank 2. After articulation begins, the local loads vary strongly as the torque ramp ends and the rotating, inclined contact configuration changes. The fluctuations persist after the target torque is reached. A fixed articulation angle therefore does not imply a fixed local raceway load.

At the $1\,\mathrm{ms}$ reference-output instants, both raceway flanks carry appreciable compressive load in $47.4\,\%$ (constant) and $16.5\,\%$ (periodic) at the outer raceway and $80.2\,\%$ and $56.4\,\%$ at the inner raceway (Table~\ref{tab:angle_extension}). An exclusively loaded non-dominant flank does not occur in either reference case. Thus, two-flank support is frequent even though the dominant flank remains the principal load path.

The contact-state percentages describe how often each configuration occurs, but not how strongly the two flanks are loaded. From Eq.~\eqref{eq:integrated_flank_share}, outer-raceway flank~1 carries $87.9\,\%$ and $93.5\,\%$ of the respective time-integrated compressive loads. At the inner raceway, flank~2 carries $85.2\,\%$ and $89.6\,\%$. Hence, even during frequent two-flank engagement, one flank provides most of the compressive loading. The dominant contacts have opposite signs of the transverse coordinate in their respective race-fixed track frames. These values concern the selected ball and cannot be assumed to apply unchanged to the other balls.

The largest sampled compressive contact forces reach approximately
$19\,\mathrm{kN}$ (constant) and $16\,\mathrm{kN}$ (periodic).
These peaks are several times larger than the force level in the
nearly straight phase of the torque ramp. However, the applied torque
also changes over that comparison, so the amplitude increase cannot
be attributed to articulation alone. Strong periodic fluctuations
continue after the torque ramp and accompany the evolving ball
positions and contact states.

\subsection{Ball--Cage Contacts and Force Transmission}\label{subsec:cage_contact_results}

\begin{figure}[htbp]
 \centering
 \includegraphics[width=0.85\linewidth]{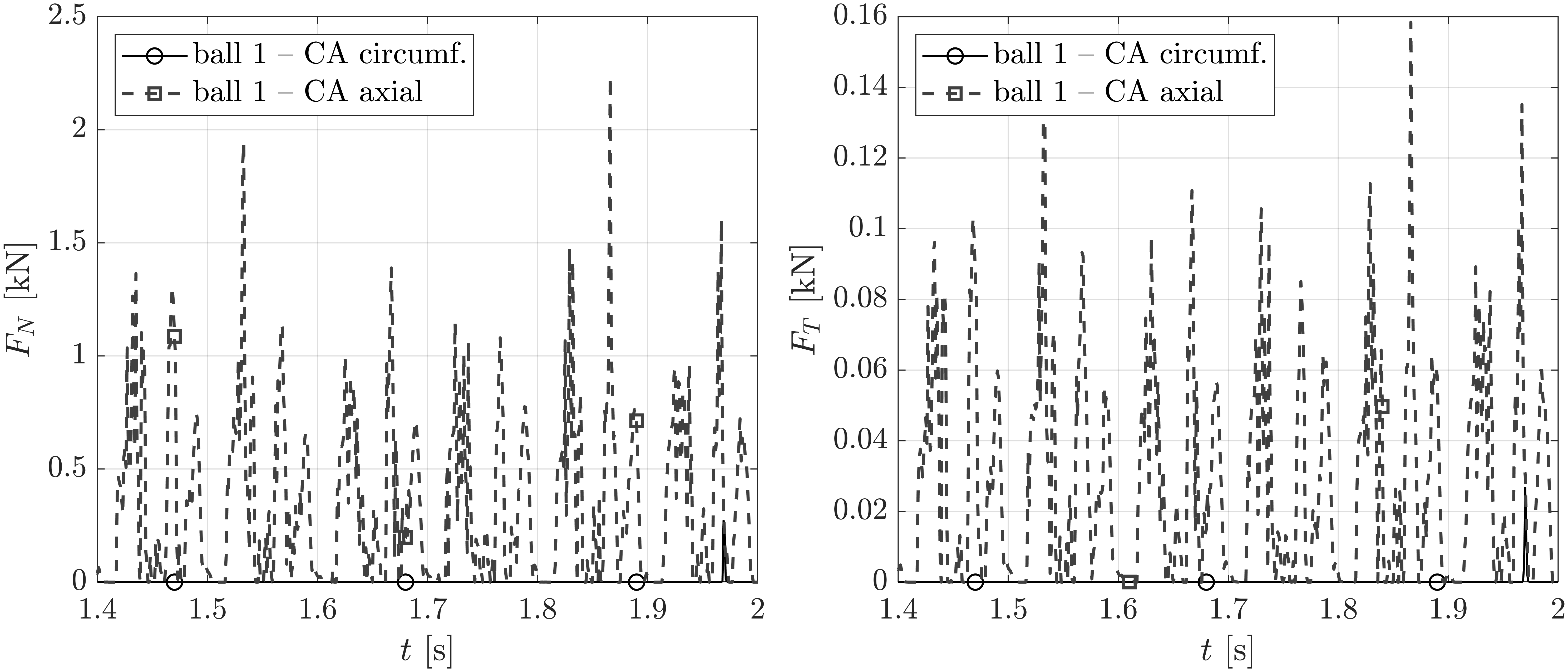}
 \caption{Normal and tangential ball--cage contact-force magnitudes of ball 1 under periodic articulation, separated into circumferential and axial cage-window contacts, for $t=1.4$--$2.0\,\mathrm{s}$ (kN).}
 \label{fig:ball_cage_forces}
\end{figure}

The cage window provides circumferential and axial contact boundaries. Fig.~\ref{fig:ball_cage_forces} illustrates the intermittent normal and tangential contact-force magnitudes on the selected ball under periodic articulation; the constant case is characterised by the peak values given below. The largest recorded compressive normal forces are $0.274\,\mathrm{kN}$ at the circumferential window and $2.236\,\mathrm{kN}$ at the axial window. For constant articulation, the corresponding values are $0.731\,\mathrm{kN}$ and $2.390\,\mathrm{kN}$. Thus, the axial boundary carries the larger local cage-contact peaks in both cases. These intermittent loads are relevant to cage-window loading and to the ball's instantaneous force balance. As for the raceway forces, the isolated cage-contact peaks depend on temporal resolution and should be interpreted as approximate model outputs (Section~\ref{subsec:temporal_sensitivity}).

\subsubsection{Vectorial load paths on the ball}\label{subsec:ball_balance}

The complete force vectors of the six contacts acting on ball 1 are grouped in the inertial frame as
\begin{equation}\label{eq:ball_contact_groups}
 \begin{aligned}
 \mathbf F_{\mathrm{OR}}&=\mathbf F_{\mathrm{OR},1}+\mathbf F_{\mathrm{OR},2},\\
 \mathbf F_{\mathrm{IR}}&=\mathbf F_{\mathrm{IR},1}+\mathbf F_{\mathrm{IR},2},\\
 \mathbf F_{\mathrm{CA}}&=\mathbf F_{\mathrm{CA,circ}}+\mathbf F_{\mathrm{CA,ax}}.
 \end{aligned}
\end{equation}
Unlike the scalar compressive-load classification, these vectors retain their signs and include positive signed normal-force contributions associated with the damping approximation. For the translational motion of the ball,
\begin{equation}\label{eq:ball_force_balance}
 \mathbf F_{\mathrm{OR}}+\mathbf F_{\mathrm{IR}}+\mathbf F_{\mathrm{CA}}+m_{\mathrm b}\mathbf g=m_{\mathrm b}\mathbf a_{\mathrm b},
\end{equation}
where all terms use the same inertial coordinate system.

\begin{figure}[htbp]
 \centering
 \includegraphics[width=0.79\linewidth]{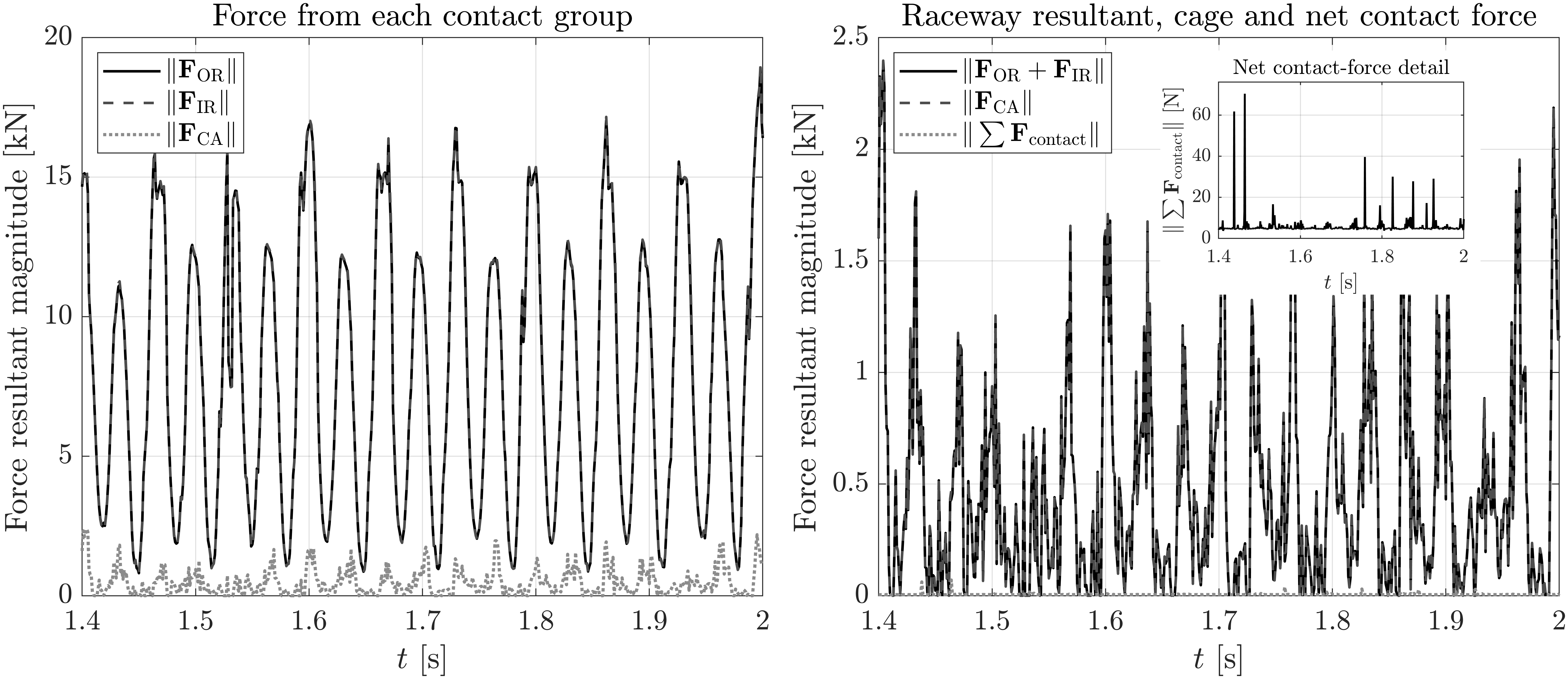}\\[1mm]
 \includegraphics[width=0.79\linewidth]{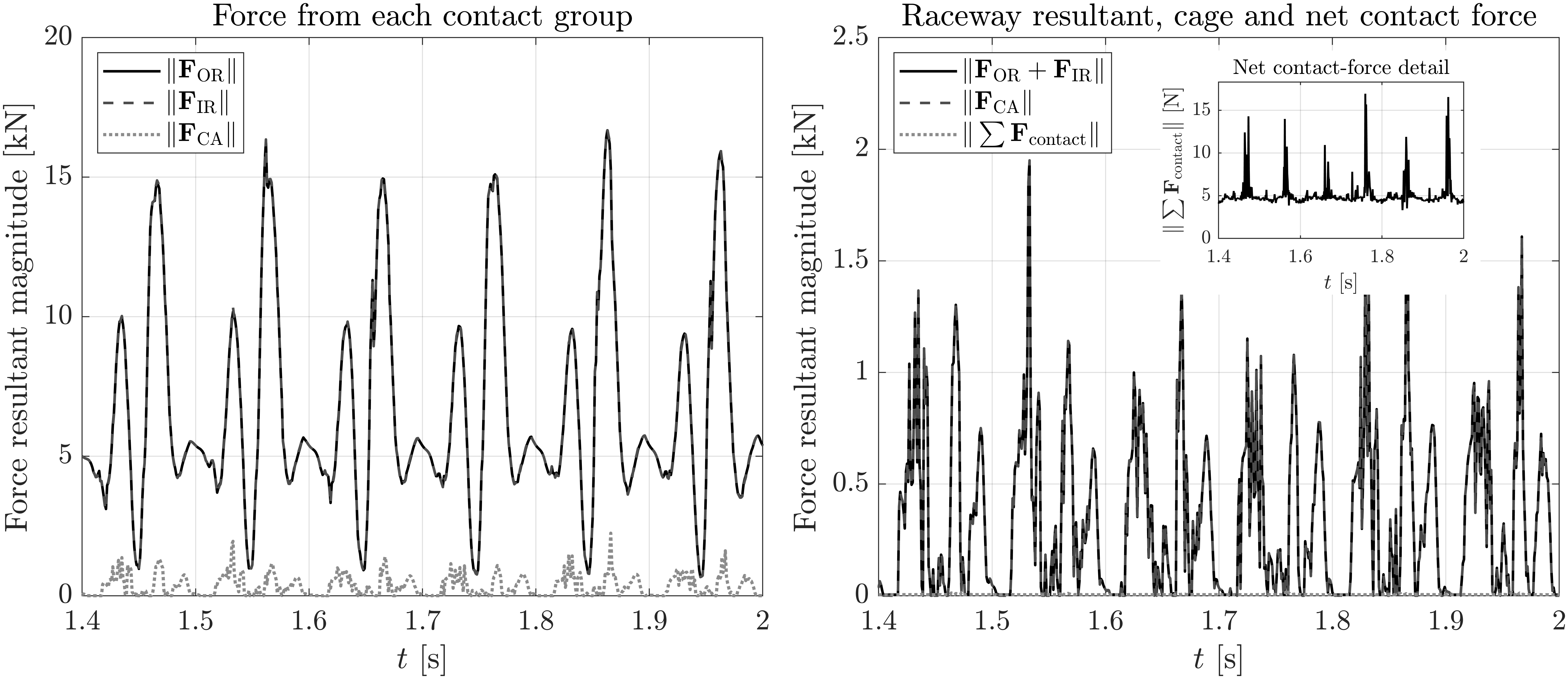}
 \caption{Resultant forces on ball 1 due to outer-raceway, inner-raceway and cage contacts for constant (upper panels) and periodic (lower panels) articulation over $t=1.4$--$2.0\,\mathrm{s}$. The plotted magnitudes are vector-sum magnitudes, not sums of individual magnitudes.}
 \label{fig:ball_load_path}
\end{figure}

Fig.~\ref{fig:ball_load_path} shows raceway-group force resultants of roughly $19\,\mathrm{kN}$ (constant) and $17\,\mathrm{kN}$ (periodic). The two raceway groups act largely in opposite directions, leaving a much smaller combined resultant. During $W$, the maximum magnitudes of $\mathbf F_{\mathrm{OR}}+\mathbf F_{\mathrm{IR}}$ are $2.396\,\mathrm{kN}$ and $2.241\,\mathrm{kN}$, respectively. These are comparable to the respective cage-force maxima of $2.397\,\mathrm{kN}$ and $2.242\,\mathrm{kN}$. Their peaks need not be simultaneous. The net contact-force magnitudes, by contrast, reach only approximately $70.5\,\mathrm N$ and $16.9\,\mathrm N$ in the same interval. The cage loads are therefore large relative to the small residual of the opposing raceway forces and contribute materially to the ball's force equilibrium even though they remain below individual raceway-force peaks.

At least one cage-window contact carries more than $0.1\,\mathrm{kN}$ compressive normal load in $75.4\,\%$ (constant) and $59.1\,\%$ (periodic) of the stored instants in $W$. These contact engagements substantiate the role of the cage as a changing load path. They do not, on their own, establish that cage contact is the unique cause of the angular-bisector deviation in Section~\ref{sec:verification}.

The residual of Eq.~\eqref{eq:ball_force_balance} is at numerical
round-off level in both reference cases. This confirms consistency
of the exported vectors with the simulated ball motion, rather than
constituting an independent validation of the contact model.

\subsection{Contact-Induced Axial Force}\label{subsec:axial_reaction_results}

Axial plunging is restrained by the compliant articulation coupling. Let $\mathbf F_{\mathrm{c,IR}}(t)$ denote the resultant force exerted by the joint-contact element on the inner race, expressed in ISYS. Its projection onto the fixed outer-race axis $\mathbf e_z$ is
\begin{equation}\label{eq:axial_reaction_projection}
 F_{\mathrm{ax}}(t)=\mathbf e_z^{\mathsf T}\mathbf F_{\mathrm{c,IR}}(t).
\end{equation}

\begin{figure}[htbp]
 \centering
 \includegraphics[width=0.48\linewidth]{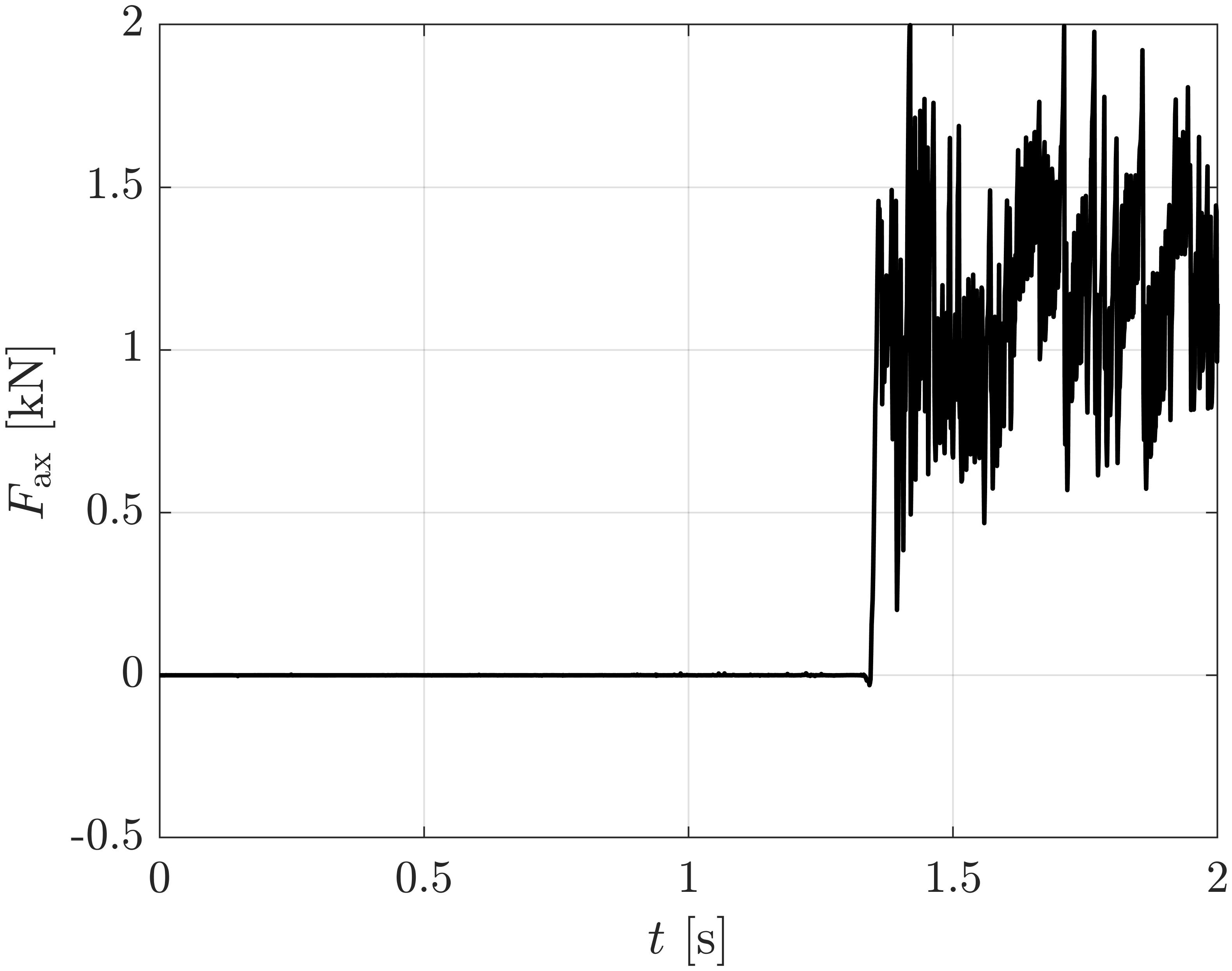}\hfill
 \includegraphics[width=0.48\linewidth]{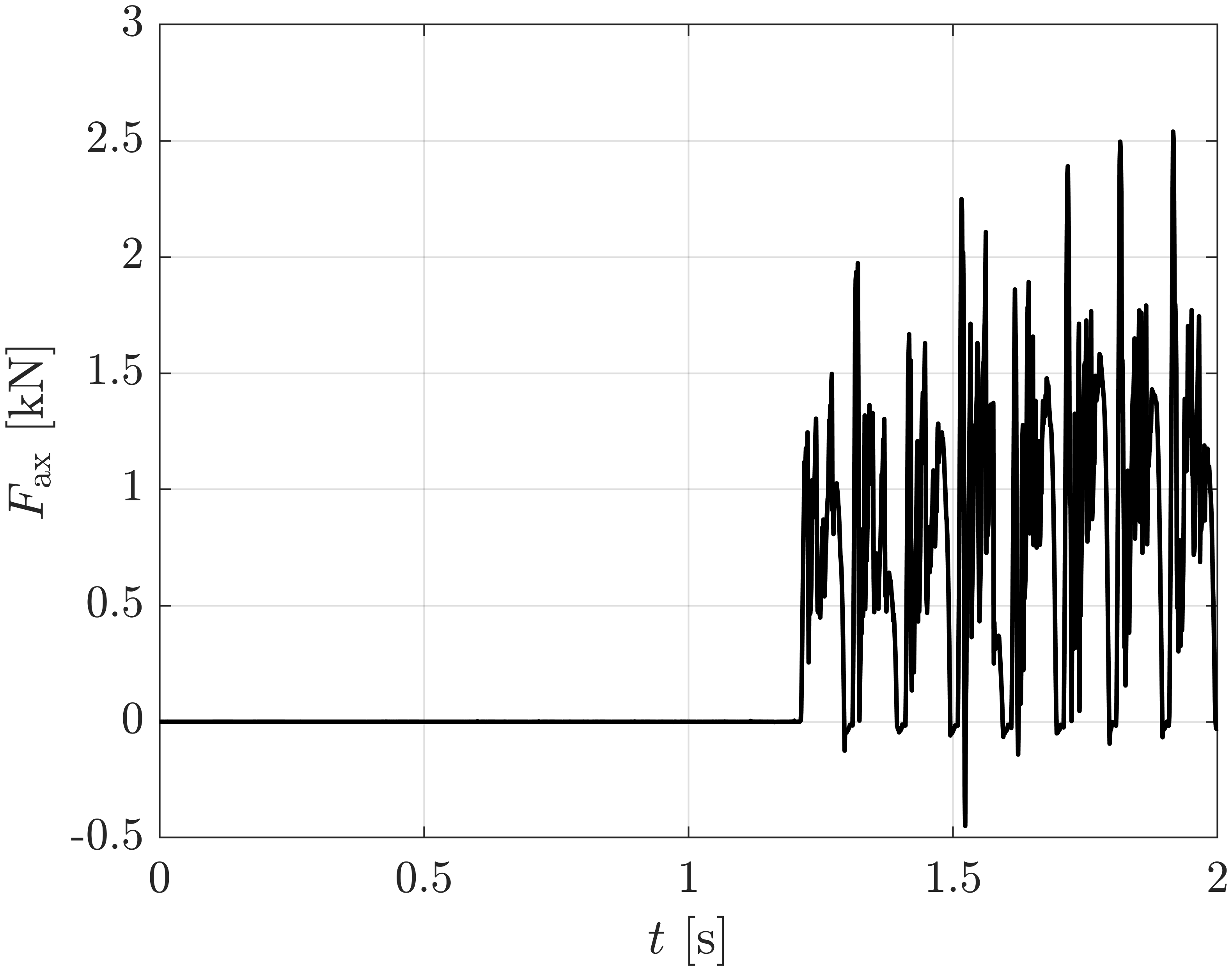}
 \caption{Contact-induced axial force $F_{\mathrm{ax}}$ acting on the inner race in kN under constant (left) and periodic (right) articulation. }
 \label{fig:axial_reaction}
\end{figure}

Before articulation, the contact-induced axial force in
Fig.~\ref{fig:axial_reaction} is nearly zero. Inclination generates
sustained axial loading with sampled peaks of approximately
$2.0\,\mathrm{kN}$ (constant) and $2.5\,\mathrm{kN}$ (periodic).
For constant articulation, the mean is $1.23\,\mathrm{kN}$
in the final fixed-angle interval $t=1.6$--$2.0\,\mathrm{s}$;
the amplitude comparison in Section~\ref{subsec:angle_dependence}
uses the longer window $W=[1.4,2.0]\,\mathrm{s}$.
Fluctuations persist even at fixed inclination because the
contact configuration changes continuously during rotation.
The axial reaction of the elastic articulation coupling is now
extracted independently from the fourth force element. On the common
window $W=[1.4,2.0]$ s, the contact and coupling means are
$+1.159$ and $-1.165$ kN in the $5.16^\circ$ constant case;
they are $+0.338$ and $-0.337$ kN at $15.47^\circ$ constant
articulation. Across all six cases the absolute difference between
the two mean axial forces is less than $0.007$ kN. These results
show that the mean axial joint-contact load is principally balanced
by the compliant support, whereas instantaneous residuals also
involve the inertia and other forces of the inner race.

\subsection{Contact-Induced Secondary Moments}\label{subsec:bending_moment_results}

The resultant moment $\mathbf M_{\mathrm{c,IR}}$ exerted by the joint-contact element on the inner race is evaluated about its TO reference marker in ISYS. Its projections onto the prescribed articulation axis and the perpendicular inertial axis are
\begin{equation}\label{eq:moment_projection}
 M_\alpha=\mathbf e_x^{\mathsf T}\mathbf M_{\mathrm{c,IR}},\qquad
 M_\beta=\mathbf e_y^{\mathsf T}\mathbf M_{\mathrm{c,IR}}.
\end{equation}
A component of the transmitted torsional moment can project onto the global $y$-axis when the shaft is inclined. Accordingly, $M_\beta$ is not by itself the idealised secondary bending couple. Section~\ref{subsec:analytical_load_checks} therefore compares the shaft-related moment components at a common reference point and additionally examines the applied-torque projection.

\begin{figure}[htbp]
 \centering
 \includegraphics[width=0.48\linewidth]{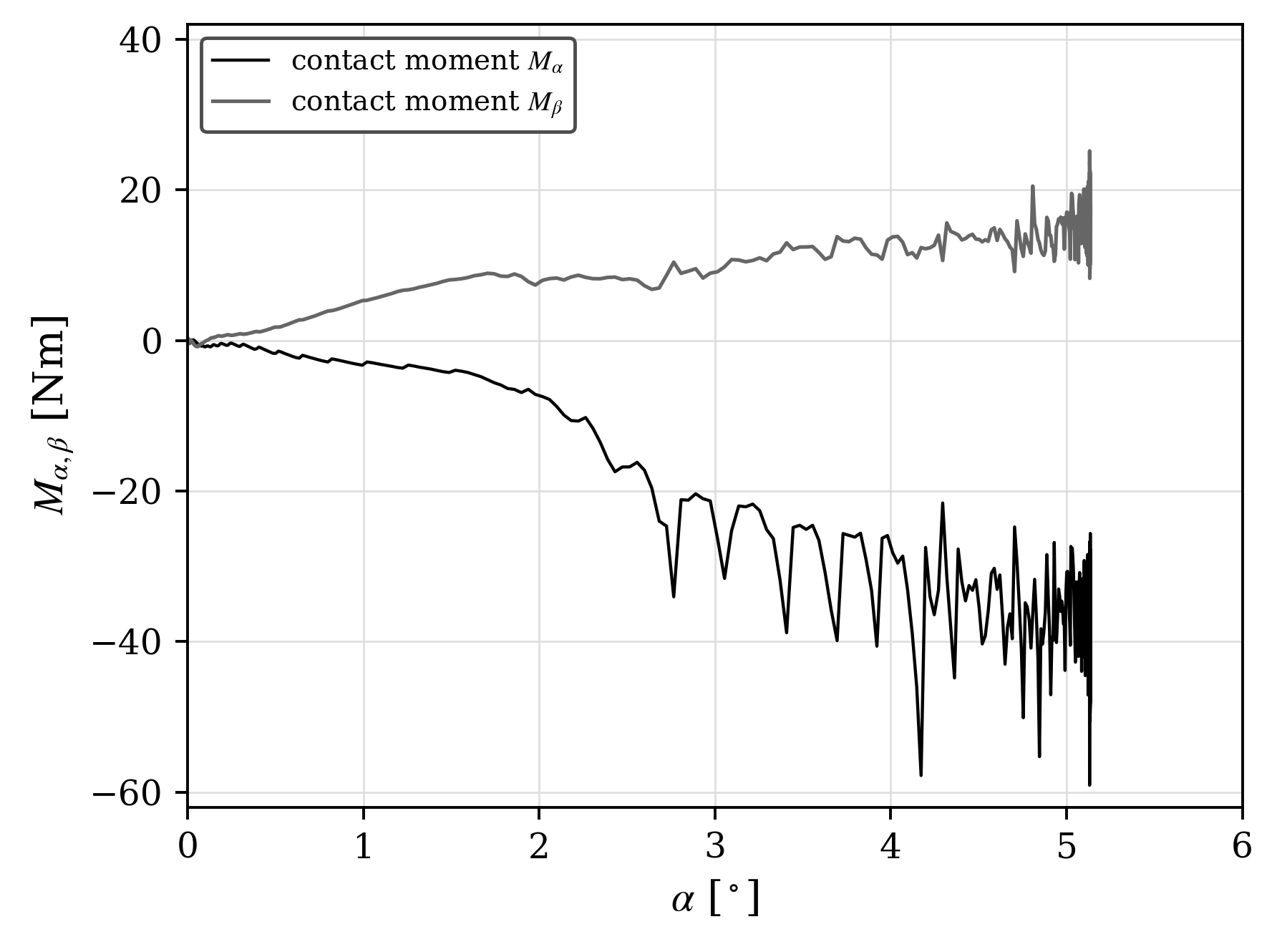}\hfill
 \includegraphics[width=0.48\linewidth]{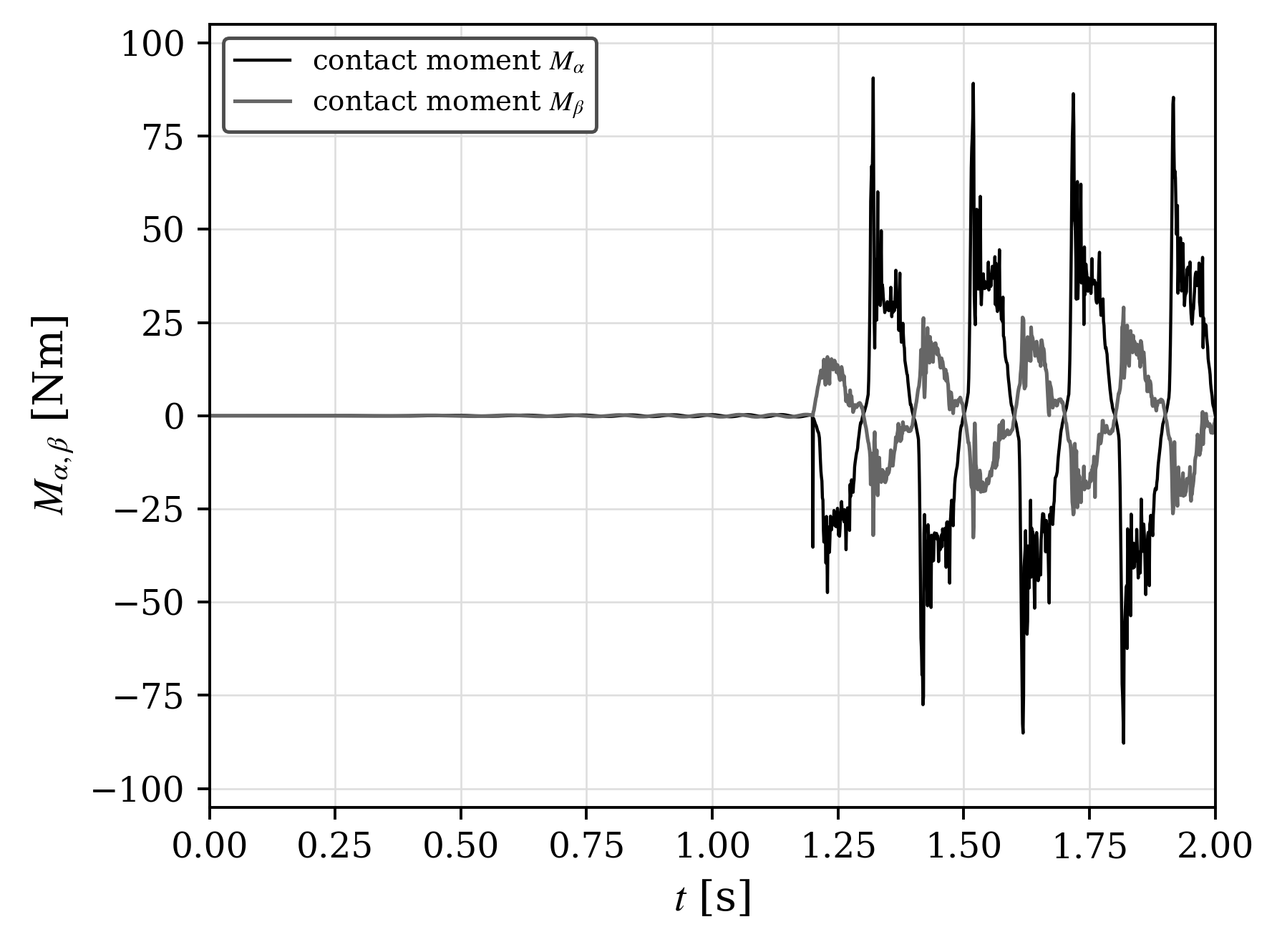}
 \caption{Contact-induced inner-race moments $M_\alpha$ and $M_\beta$ (Nm) about the TO reference marker, expressed in ISYS. Left: constant-articulation history versus inclination; fluctuations at the final fixed angle appear as vertically clustered values. Right: periodic-articulation time histories.}
 \label{fig:bending_moments}
\end{figure}

In Fig.~\ref{fig:bending_moments}, the contact forces exert a
restoring moment component on the inner race: $M_\alpha$ becomes
negative with positive articulation. Its mean during the final
fixed-angle interval is approximately $-37\,\mathrm{Nm}$,
with fluctuations despite constant inclination.
Periodic articulation produces alternating moments, with
$M_\alpha$ ranging from approximately $-88$ to
$91\,\mathrm{Nm}$ and $M_\beta$ from $-33$ to
$29\,\mathrm{Nm}$. The latter global component also
contains a projection of the transmitted torsional moment.

Together, these results relate local raceway and cage load paths
to the contact-induced moment on the inner race. The separate
coupling data substantiate its transmission into the elastic
support. For constant $5.16^\circ$ articulation, the contact-moment
mean about the inertial articulation axis is $-36.9$ Nm over
$W=[1.4,2.0]$ s, while the coupling's mean moment transported
to the same reference point is $+34.6$ Nm. The remaining
instantaneous moment balance also includes inertia and the
applied torque. Contact- and coupling-moment components must
therefore not be treated as interchangeable secondary couples.

\subsection{Sensitivity to articulation amplitude}
\label{subsec:angle_dependence}

The amplitude study uses the operating points defined in
Table~\ref{tab:operating_cases}, with all other model parameters unchanged.
It tests whether the identified load-sharing mechanism persists across
the three prescribed inclinations.

\begin{figure}[htbp]
    \centering
    \includegraphics[width=0.92\linewidth]
        {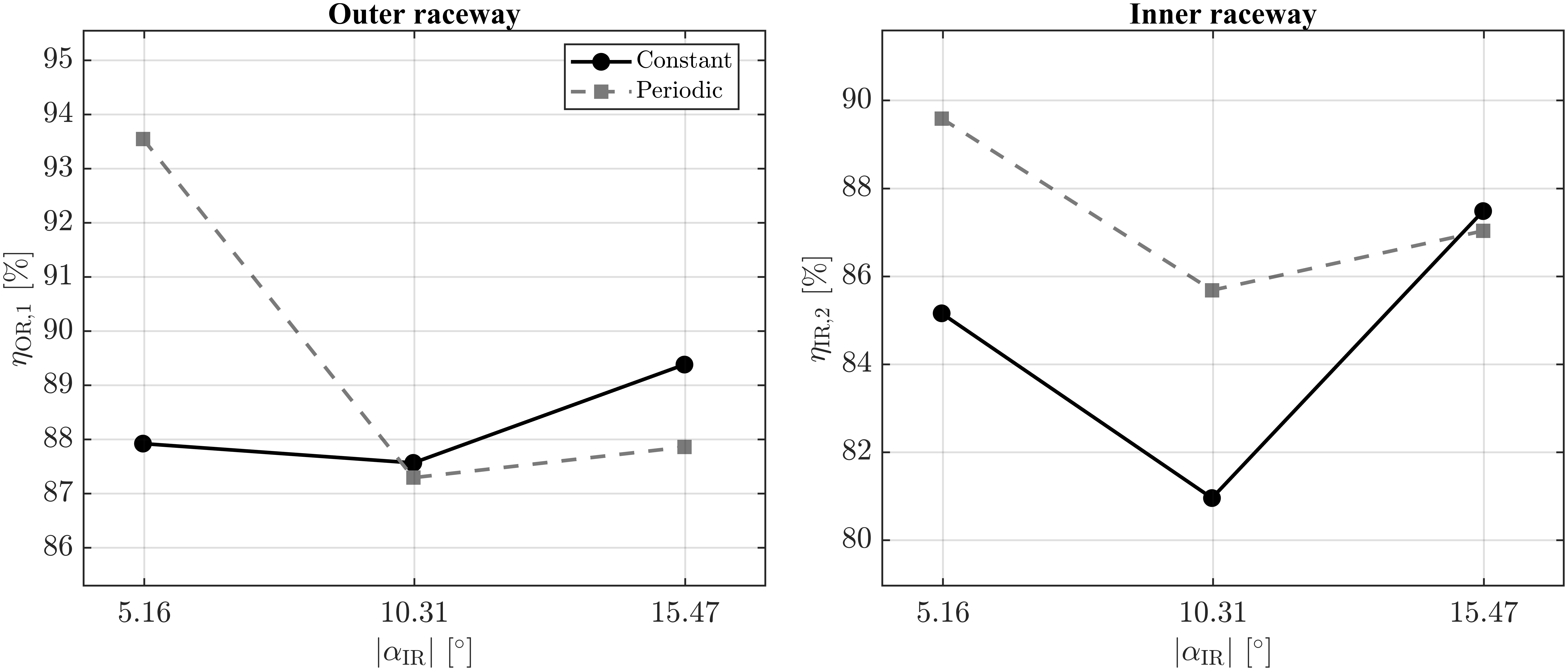}
    \caption{Time-integrated compressive normal-load
    shares on the dominant geometric flanks of ball~1
    for the different articulation amplitudes.
    Constant and periodic articulation are
    distinguished. Results refer to
    $W=[1.4,2.0]\,\mathrm{s}$ on the common
    $1\,\mathrm{ms}$ output grid. The connecting lines serve only as visual guides between the three simulated amplitudes.}
    \label{fig:angle_flank_shares}
\end{figure}

\begin{figure}[htbp]
    \centering
    \includegraphics[width=0.92\linewidth]
        {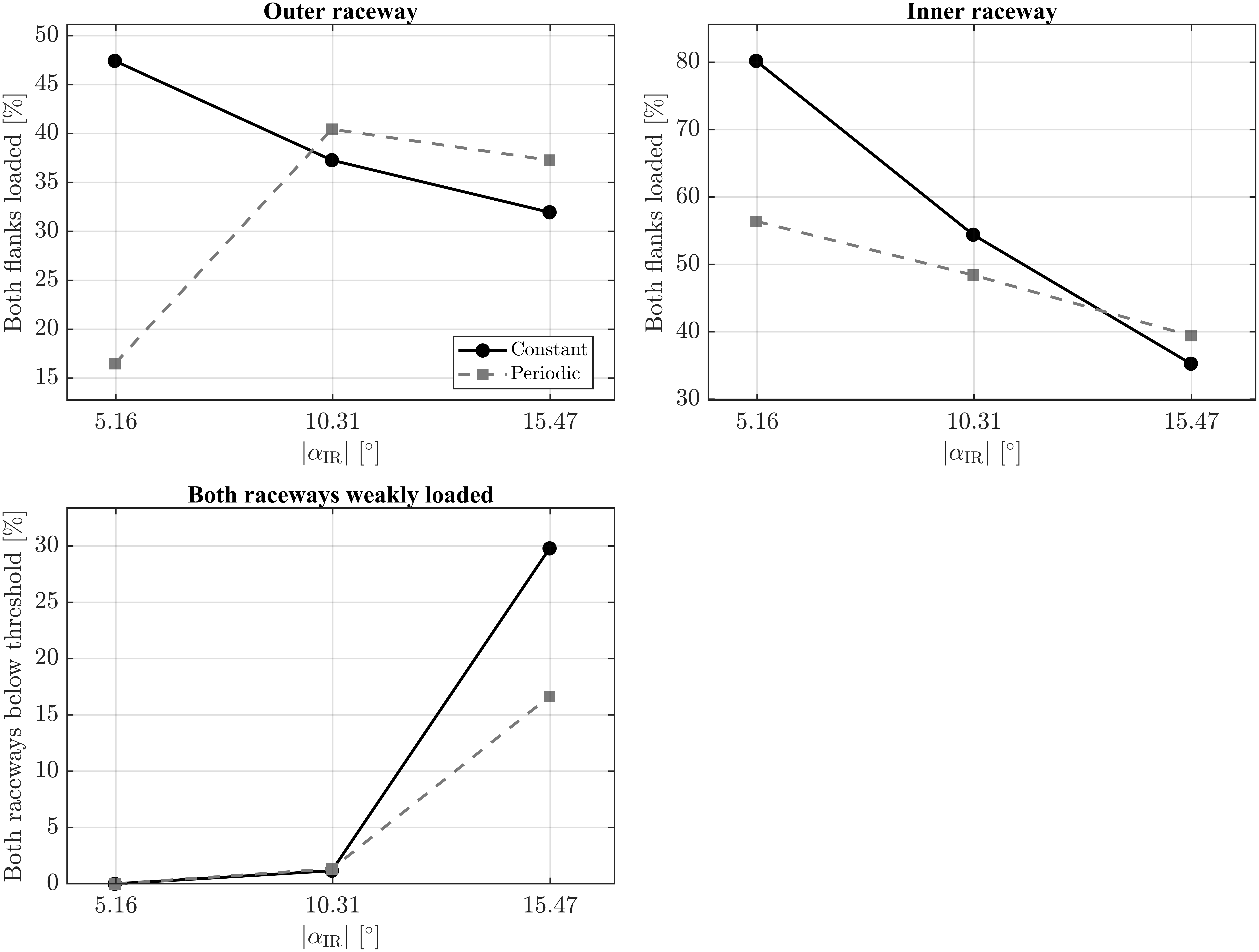}
    \caption{Sample-count fractions of simultaneous
    compressive loading at both geometric flanks of
    the outer and inner raceways, and of samples
    with compressive normal-load sums at or below
    $0.1\,\mathrm{kN}$ at both raceways of ball~1.
    Each flank is considered appreciably loaded
    when its compressive normal force exceeds
    $0.1\,\mathrm{kN}$. This threshold is a
    post-processing convention and does not modify
    the computed contact forces. The common evaluation
    interval is $W=[1.4,2.0]\,\mathrm{s}$. Lines connect the simulated amplitudes as visual guides.}
    \label{fig:angle_contact_states}
\end{figure}

\begin{figure}[htbp]
 \centering
 \includegraphics[width=0.48\linewidth]{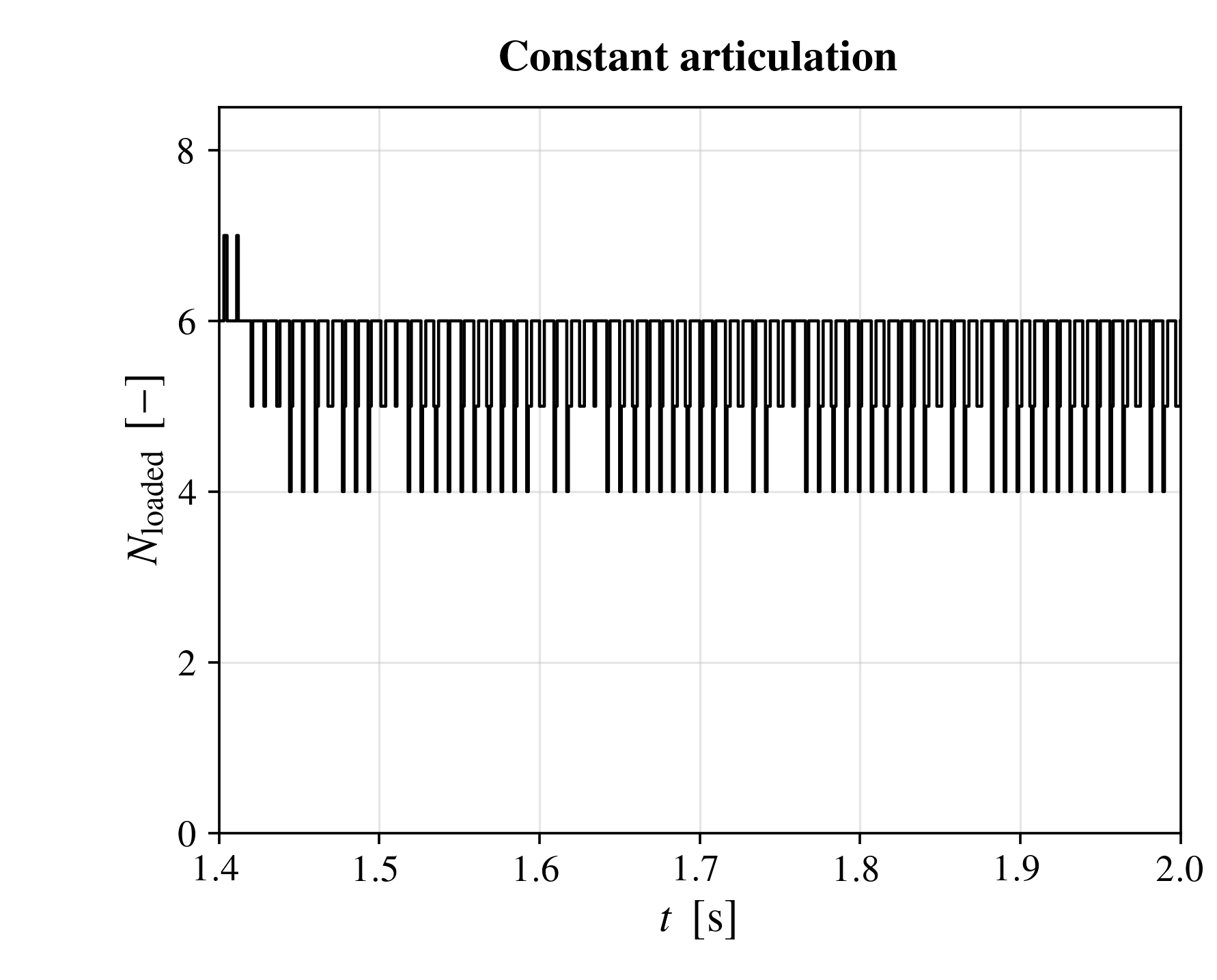}\hfill
 \includegraphics[width=0.48\linewidth]{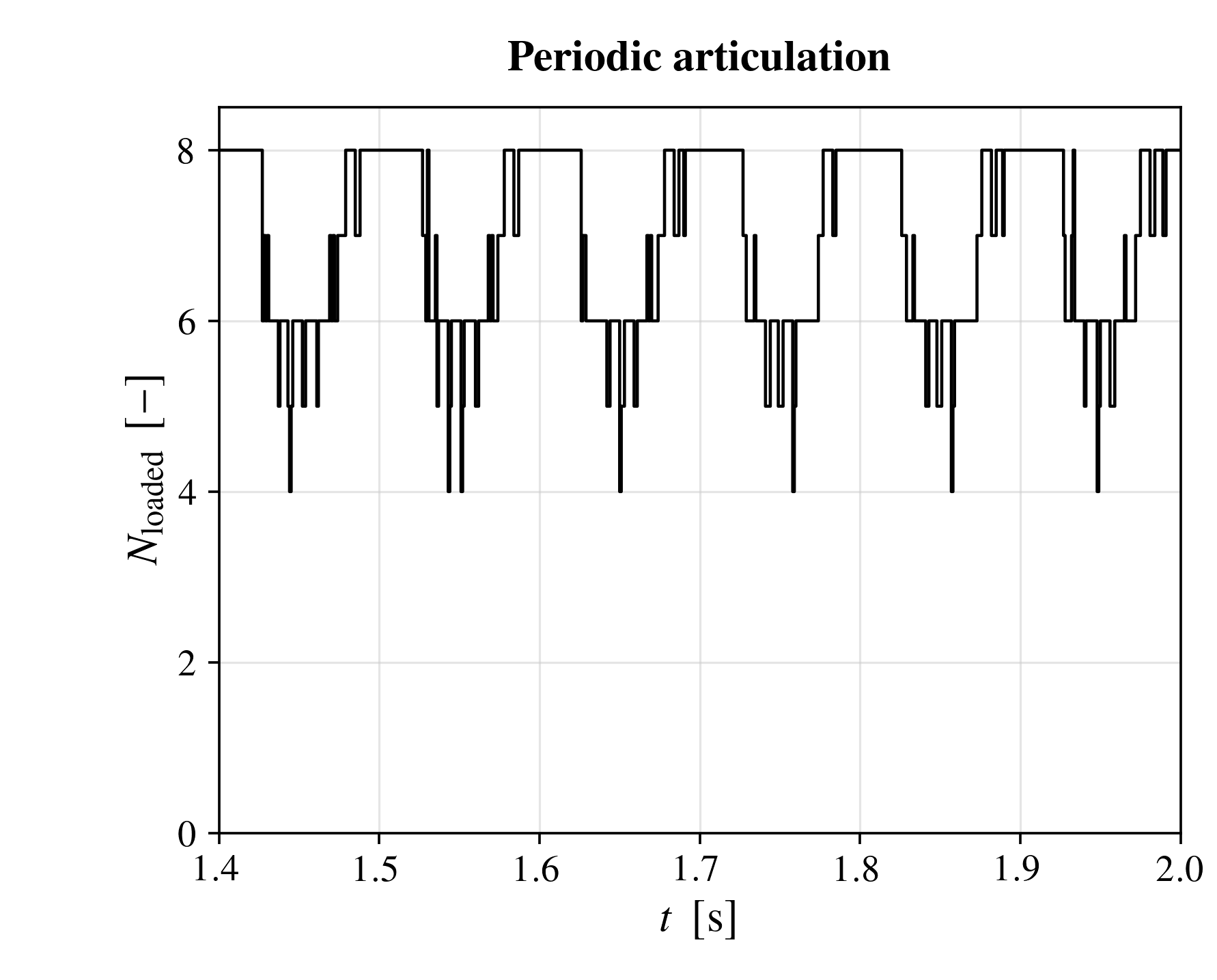}
 \caption{Number of the eight balls carrying appreciable compressive
 raceway load at $15.47^\circ$: constant (left) and periodic
 (right) articulation. Each ball is counted as loaded when at least
 one of its two raceways exceeds $0.1$ kN. Time interval
 $W=[1.4,2.0]$ s; common $1$ ms sampling.}
 \label{fig:all_balls_loading}
\end{figure}

\begin{figure}[htbp]
    \centering
    \includegraphics[width=0.92\linewidth]
        {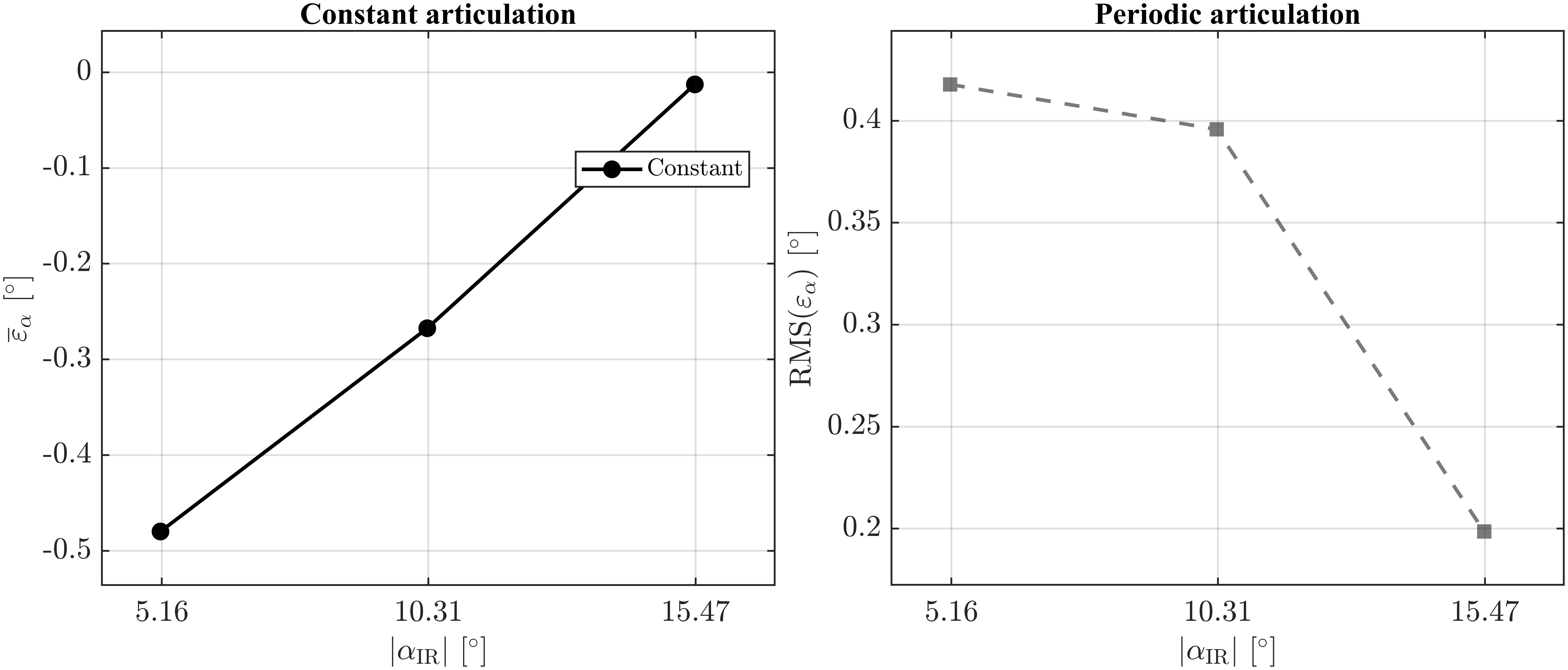}
    \caption{Deviation of the cage inclination from
    the ideal angular-bisector orientation.
    Left: mean signed deviation for constant
    articulation over $t=1.6$--$2.0\,\mathrm{s}$.
    Right: RMS deviation for periodic articulation
    over $W=[1.4,2.0]\,\mathrm{s}$. Lines serve as visual guides only.}
    \label{fig:angle_cage}
\end{figure}

\begin{figure}[htbp]
    \centering
    \includegraphics[width=0.93\linewidth]
        {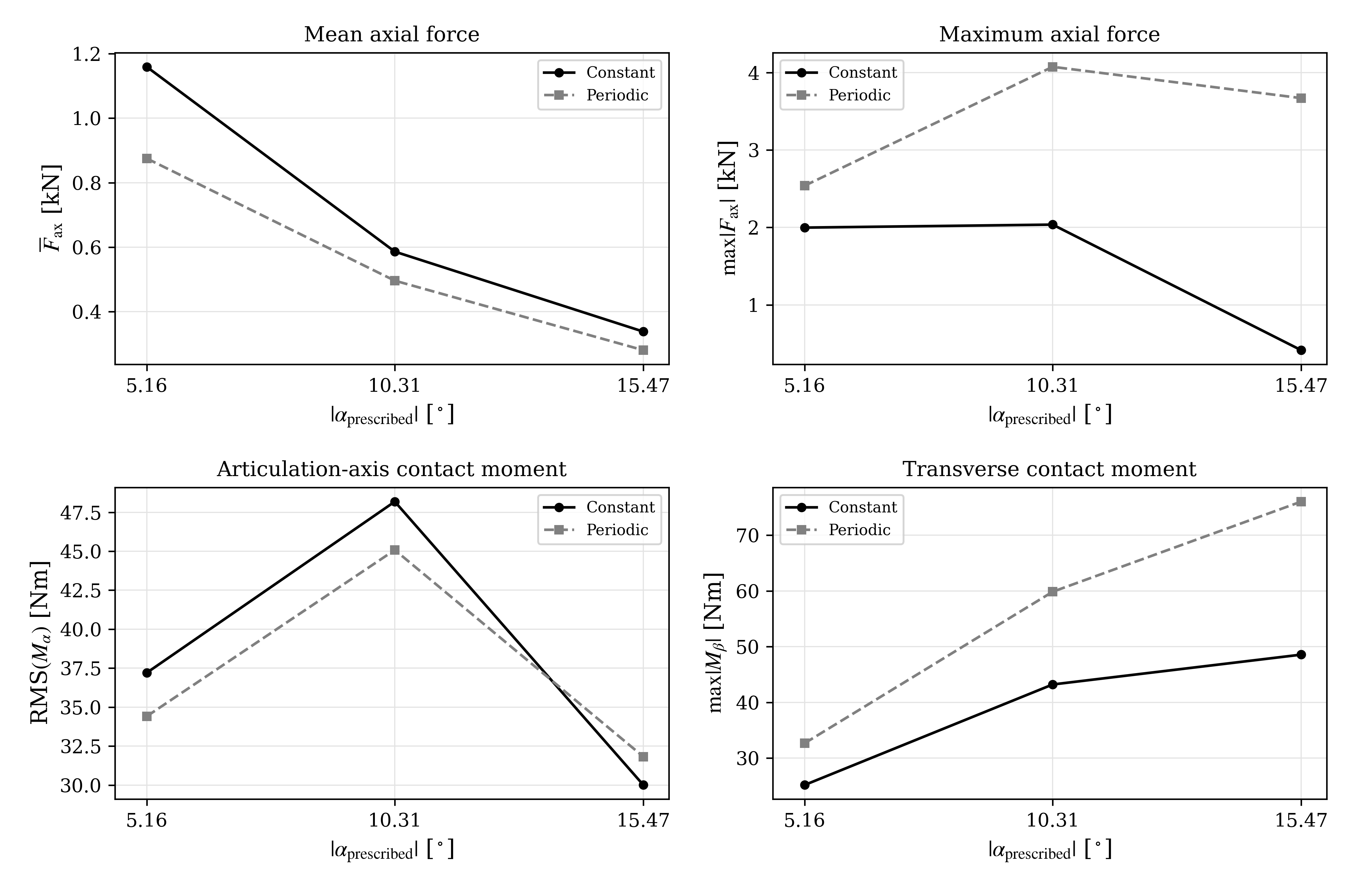}
    \caption{Dependence of contact-induced inner-race
    loads on the prescribed articulation
    amplitude. Shown are the mean axial force,
    the maximum sampled absolute axial force,
    the RMS articulation-axis moment $M_\alpha$,
    and the maximum sampled magnitude of the
    transverse moment $M_\beta$.
    Statistics use $W=[1.4,2.0]\,\mathrm{s}$
    and the common $1\,\mathrm{ms}$ output grid. Lines connect discrete operating points and are not fitted load--angle relationships.}
    \label{fig:angle_reactions}
\end{figure}

The geometrically fixed flank assignment and the
compressive normal-force definition of
Section~\ref{subsubsec:flank_load_sharing}
are retained. All comparative contact-load and cage-orientation
statistics are evaluated on a common
$1\,\mathrm{ms}$ output grid over
$W=[1.4,2.0]\,\mathrm{s}$. For constant articulation, this window includes the final portion of the articulation ramp; the separate fixed-angle cage statistic uses $t=1.6$--$2.0\,\mathrm{s}$. Flank-load shares and
contact-state fractions refer to the selected ball~1,
while cage orientation and the reported contact-induced
inner-race resultants are joint-level quantities. The articulation amplitudes reported in
Table~\ref{tab:angle_extension} and Figs.~\ref{fig:angle_flank_shares}--\ref{fig:angle_reactions} correspond to the prescribed values.

% Automatically generated results table
\begin{table}[htbp]
\centering
\small
\caption{Influence of articulation amplitude on the dominant compressive flank-load shares and simultaneous flank engagement for ball~1. All percentages are evaluated over $W=[1.4,2.0]\,\mathrm{s}$ on a common $1\,\mathrm{ms}$ output grid with a $0.1\,\mathrm{kN}$ normal-force threshold. The last column denotes the fraction of samples for which both raceway normal-force sums are at or below this threshold.}
\label{tab:angle_extension}
\begin{tabular}{llrrrrr}
\hline
$|\alpha|$ & Case & OR flank~1 & IR flank~2 & OR both & IR both & Both low \\
$(^\circ)$ & & $(\%)$ & $(\%)$ & $(\%)$ & $(\%)$ & $(\%)$ \\
\hline
5.16 & Constant & 87.9 & 85.2 & 47.4 & 80.2 & 0.0 \\
5.16 & Periodic & 93.5 & 89.6 & 16.5 & 56.4 & 0.0 \\
10.31 & Constant & 87.6 & 81.0 & 37.3 & 54.4 & 1.2 \\
10.31 & Periodic & 87.3 & 85.7 & 40.4 & 48.4 & 1.3 \\
15.47 & Constant & 89.4 & 87.5 & 31.9 & 35.3 & 29.8 \\
15.47 & Periodic & 87.9 & 87.0 & 37.3 & 39.4 & 16.6 \\
\hline
\end{tabular}
\end{table}

% Automatically generated after all six runs have been checked.
The same dominant geometric contacts transmit the largest share of the
compressive normal load in all six cases: outer-raceway flank~1 and
inner-raceway flank~2 (Table~\ref{tab:angle_extension} and
Fig.~\ref{fig:angle_flank_shares}).
Their integrated shares lie between approximately $81$ and $94\,\%$.
Thus, increasing articulation does not reverse the predominant load path,
although the balance between the two flanks changes with the imposed motion.

The occurrence of simultaneous flank engagement changes substantially
with the articulation amplitude (Fig.~\ref{fig:angle_contact_states}).
At the inner raceway, the frequency of two-flank loading decreases
with amplitude in both operating profiles; the outer-raceway trend is
less systematic. At the largest amplitude, both raceway normal-load
sums remain below the $0.1\,\mathrm{kN}$ classification threshold
in approximately $30\,\%$ of the constant and $17\,\%$ of the periodic
samples. Hence, the dominant geometric flanks remain the same
even as the selected ball experiences substantial changes in
its local load-support states.

\paragraph{Load transfer across all eight balls.}
The weakly loaded states of ball~1 do not imply a loss of load
transmission through the complete joint. The stored normal-force
vectors were evaluated for all eight balls with the same
$0.1$ kN threshold: a ball is called weakly loaded only when the
compressive normal-force sums at \emph{both} raceways do not
exceed the threshold. In the $5.16^\circ$ cases all eight balls
carry appreciable raceway load at every sampled instant. At
$10.31^\circ$ the mean number of appreciably loaded balls is
$7.96$ (constant) and $7.98$ (periodic). At $15.47^\circ$ it
decreases to $5.63$ and $6.96$, respectively, with a minimum of
four simultaneously loaded balls in either case. The fraction
of all ball--time samples classified as weakly loaded reaches
$29.6\,\%$ (constant) and $13.0\,\%$ (periodic) at this angle.
At no sampled instant are all eight balls weakly loaded.
These findings demonstrate redistribution of the load-bearing
contact states across the balls; they do not prove equal
sharing of the transmitted torque among the remaining contacts.

The cage deviation from the ideal angular bisector also depends on the
imposed articulation amplitude (Fig.~\ref{fig:angle_cage}).
For constant articulation, the mean signed deviation approaches zero,
from approximately $-0.48^\circ$ at the lowest amplitude to
$-0.01^\circ$ at the highest. Under periodic articulation,
the corresponding RMS deviations decrease from approximately
$0.42^\circ$ to $0.20^\circ$. The signed mean and RMS describe
different aspects of cage motion and are reported separately.

At the largest prescribed articulation amplitude,
the increased occurrence of weakly loaded raceway
states indicates a substantial change in the local
load-transmission pattern of the selected ball,
despite the persistence of the dominant geometric
flank assignment.

The secondary contact-induced inner-race loads follow a different
amplitude dependence from the dominant flank shares
(Fig.~\ref{fig:angle_reactions}). The mean axial contact load
decreases with increasing articulation amplitude for both profiles,
whereas the sampled axial-load maxima do not change monotonically.
For constant articulation, the mean contact moment $M_\alpha$
remains negative over the examined amplitudes; the figure shows
RMS magnitudes, not these signed means. The periodic cases also produce substantial transverse moment
peaks. The distinction between these global contact-moment
components and the idealised shaft-related secondary couple is
examined using a common reference point and shaft-plane
projections in Section~\ref{subsec:analytical_load_checks}.

At fixed excitation frequency, increasing the
periodic articulation amplitude also increases
the prescribed inclination rate and acceleration.
The observed differences must therefore not be
interpreted as isolated quasistatic angle effects.
In addition, the simplified contact compliance and
the temporal sensitivity of individual force peaks
limit their quantitative interpretation.

The changing proportions of weakly loaded states and simultaneous
flank engagement show that articulation modifies the local load
paths even when their dominant geometric locations persist.

\FloatBarrier

\section{Conclusions and Outlook}\label{sec:conclusions}

The central result of this contact-resolved DOJ analysis is the
distinction between \emph{how often} a contact path is active and
\emph{how much} load it transmits. For the selected ball, the dominant raceway flank carries about
$81$--$94\,\%$ of the integrated compressive load, yet the
opposing flank is frequently engaged. The corresponding
cage-window contacts form additional changing load paths, and
the combination cannot be represented solely by a single
torque-carrying raceway flank.

At the reference inclination, both inner-raceway flanks carry
appreciable load in about $80\,\%$ (constant) and $56\,\%$
(periodic) of the stored samples. Cage contact forces reach
the kilonewton range and contribute materially to the
ball-force balance. These local load paths coexist with an
inner-race axial contact load of about $1.2\,\mathrm{kN}$
in the final constant-angle interval and a mean
articulation-axis contact moment of about
$-37\,\mathrm{Nm}$, which opposes positive inclination.
The separately extracted coupling reactions carry nearly
opposite mean axial force and articulation-axis moment contributions,
confirming their role in supporting the modelled joint.

Across the six operating cases, the dominant geometric flanks
remain unchanged, while two-flank engagement, the incidence of
weakly loaded states, cage alignment and secondary contact loads
depend on the imposed articulation history. In particular,
increasing inclination does not imply a monotonic change in
every local contact load or sampled secondary-load peak.
Two analytical load-scale checks complement these results: the nearly straight normal-force estimate agrees with the calculated eight-ball mean to within approximately $0.6\,\%$, and the projected shaft-axis contact torque differs from the applied torque by at most $3.6\,\%$ in mean magnitude. A further direction-resolved comparison for constant articulation confirms that the signed in-plane coupling moments do not generally reproduce the idealised $T\tan(|\alpha|/2)$ secondary-couple scale. However, the mean in-plane contact, coupling and applied-torque contributions nearly cancel, supporting the consistency of the simulated moment transfer. The full eight-ball evaluation confirms that weak loading of the selected ball at $15.47^\circ$ coexists with load transmission by other balls.

The temporal-resolution comparison supports the inferred
dominant load paths and integrated shares: the two most
refined constant-articulation runs differ by less than
$0.1$ percentage points in integrated flank shares.
Instantaneous force peaks are more sensitive to time integration.

\paragraph{Scope and limitations.}
The findings refer to the investigated confidential geometry
and the elastically restrained axial configuration. The contact
law uses representative fixed curvature radii and phenomenological
normal damping; short tensile damping contributions and
integration-step sensitivity limit the interpretation of individual
force peaks. Flank statistics are reported for a selected ball; the complementary
eight-ball check resolves only whether each ball carries appreciable
raceway load, not its complete flank-resolved torque share. The present
joint configuration has no independent experimental validation.
Future work can examine the influence of cage clearance and axial
support compliance, phase-resolved load orders and contact-model
sensitivities. The present conclusions do not rely on these
unperformed studies.

\section*{Data availability}
The detailed joint geometry and raw simulation data
are subject to confidentiality restrictions and cannot
be made publicly available. The analysis definitions,
reported numerical results and evaluation conventions
are provided in the manuscript.

%
% \paragraph{Acknowledgment} The authors gratefully acknowledge the financial support provided by the German Research Foundation (Deutsche Forschungsgemeinschaft -- DFG) through the research grant EI 1188/3-1 (project number: 497531141).
\paragraph{Acknowledgment} This publication was realised within the framework of the joint project Kompetenzzentrum eMobility – Ausbau des Forschungsschwerpunktes Automotive mit Fokus auf eine nachhaltige Elektromobilität and was funded by the European Union and the state of Saxony-Anhalt, grant number ZS/2023/11/181955.
\cleardoublepage
\bibliographystyle{./bib/IEEEtranDOI}
\phantomsection
\addcontentsline{toc}{section}{References}
\bibliography{./bib/references}
\end{document}